\ifx\XeTeXrevision\undefined\pdfoutput=1\fi
\documentclass[sigconf, nonacm]{acmart}
\usepackage{amsmath,amsthm}
\usepackage{booktabs}
\usepackage{graphicx}
\usepackage{pgfplots}
\pgfplotsset{compat=1.18}
\usepackage{tikz}
\usetikzlibrary{arrows.meta,positioning}
\usepackage{algorithm}
\usepackage{algorithmic}
\usepackage{microtype}
\usepackage{array}
\usepackage{placeins}

\newtheorem{proposition}{Proposition}
\newtheorem{lemma}{Lemma}
\theoremstyle{definition}
\newtheorem{definition}{Definition}
\newtheorem{remark}{Remark}

\newcommand{\IGLatPfi}{1.41}
\newcommand{\IGLatPnn}{3.88}
\newcommand{\IGReplayN}{271}
\newcommand{\IGReplayPfi}{4.09}
\newcommand{\IGReplayPnn}{6.48}
\newcommand{\IGPoolOffPfi}{0.25}
\newcommand{\IGPoolOnPfi}{0.26}

\newcommand{\IGPoolAiBlk}{1,118}

\newcommand{\IGCsTableRows}{
C1: Temporal (\texttt{TS(6)/TS(0)/DATE}) & 10 & 10/10 (0/0) & \textbf{10/10} & \textbf{0} & \textbf{0} & Exact sub-second vs.\ \texttt{DATE} bounds \\
C2: Grounded / \texttt{SUM(DISTINCT)} & 8 & 8/8 (0/0) & \textbf{8/8} & \textbf{0} & \textbf{0} & Flags ungrounded filters \& distinct sums \\
C3: Outer-Join Multiplicity ($\mathcal{M}_E$) & 8 & 8/8 (0/0) & \textbf{8/8} & \textbf{0} & \textbf{0} & Covers $1{:}N$, $M{:}N$, sibling chasms \\
C4: Valid CTE / Semi-Join Rewrites & 6 & 6/6 (0/0) & \textbf{6/6} & \textbf{0} & \textbf{0} & Zero false rejects on valid CTE keys \\
C5: Ambiguous / Window / DML & 8 & 8/8 (0/0) & \textbf{8/8} & \textbf{0} & \textbf{0} & Safe abstain on out-of-fragment SQL \\
C7: Adversarial Soundness Battery & 36 & 6/36 (30/0) & \textbf{36/36} & \textbf{0} & \textbf{0} & CTE fanout, outer \texttt{ON}, \texttt{ROLLUP}, \texttt{5} vs.\ \texttt{50} \\
C8: Valid SQL Idioms & 12 & 2/12 (0/10) & \textbf{12/12} & \textbf{0} & \textbf{0} & \texttt{GROUP BY 1}, 1-row scalar CTE, \texttt{'update'} \\
C9: Red-Team Hardening Battery & 16 & 7/16 (9/0) & \textbf{16/16} & \textbf{0} & \textbf{0} & Child-key CTE, uncorr.\ \texttt{EXISTS}, \texttt{FILTER}, \texttt{OFFSET} \\
\midrule
\textbf{Screening Decisions (incl.\ req.\ rej.)} & \textbf{104} & 55/104 (39/10) & \textbf{104/104} & \textbf{0} & \textbf{0} & \textbf{100\% exact; 1.41\,ms P50} \\
C6: Out-of-Scope Same-Literal Swaps & 8 & 1/8 (7 pass) & 1/8 & 7* & --- & \texttt{<5}, \texttt{*5}, \texttt{MIN} (*boundary) \\
}

\newcommand{\IGCfiveCleanRows}{
\texttt{gpt-4.1} (30, 15\,Nat) & 18/30 (1\,SW) & 18/30 (1\,SW) & \textbf{18/30} (1\,SW) & 1 (0) & 0W/0L ($p=1.000$) \\
\texttt{4.1-mini} (30, 9\,Nat) & 15/30 (0\,SW) & 14/30 (1\,SW) & \textbf{14/30} (1\,SW) & 3 (0) & 0W/0L ($p=1.000$) \\
\textbf{Pooled} (60, 24\,Nat) & 33/60 (1\,SW) & 32/60 (2\,SW) & \textbf{32/60} (2\,SW) & 4 (0) & 0W/0L ($p=1.000$) \\
}

\newcommand{\IGCsevenCleanRows}{
\texttt{gpt-4.1} \texttt{G1}: TS+Peer (12) & 7/12 (5\,SW) & 7/12 (5\,SW) & \textbf{12/12} & +5 & 5 $\to$ \textbf{0} & 5 (0) \\
\texttt{gpt-4.1} \texttt{G2}: Sibling Sum (12) & 12/12 (0\,SW) & 12/12 (0\,SW) & \textbf{12/12} & +0 & 0 $\to$ \textbf{0} & 0 (0) \\
\texttt{gpt-4.1} \texttt{G3}: Parent $1{:}N$ (12) & 12/12 (0\,SW) & 11/12 (1\,SW) & \textbf{11/12} & +0 & 1 $\to$ \textbf{0} & 1 (0) \\
\texttt{gpt-4.1} \texttt{G4}: Clean $N{:}1$ (12) & 12/12 (0\,SW) & 11/12 (0\,SW) & \textbf{11/12} & +0 & 0 $\to$ \textbf{0} & 0 (0) \\
\midrule
\textbf{\texttt{gpt-4.1} Total ($N=48$, 30\,Nat)} & 43/48 (5\,SW) & 41/48 (85.4\%) & \textbf{46/48 (95.8\%)} & \textbf{+5} ($p=0.0625$) & 6 $\to$ \textbf{0} & 6 (0) \\
\textbf{\texttt{4.1-mini} Total ($N=48$, 7\,Nat)} & 37/48 (11\,SW) & 30/48 (62.5\%) & \textbf{40/48 (83.3\%)} & \textbf{+10} ($p=0.0020$) & 11 $\to$ \textbf{1} & 11 (1) \\
\midrule
\textbf{Pooled ($N=96$)} & 80/96 (16\,SW) & 71/96 (74.0\%) & \textbf{86/96 (89.6\%)} & \textbf{15W/0L} ($p=6.1\times 10^{-5}$) & 17 $\to$ \textbf{1} & 17 (1) \\
}

\begin{document}
\title[IntentGuard: SQL Recovery When the Initial Query Is Wrong]{IntentGuard: SQL Recovery When the Initial Query Is Wrong}

\author{Jiaheng Huang}
\affiliation{%
  \institution{NVIDIA}
  \city{Shenzhen}
  \country{China}
}
\email{kilianh@nvidia.com}

\author{Dingfeng Wang}
\affiliation{%
  \institution{NVIDIA}
  \city{Shenzhen}
  \country{China}
}
\email{dwang@nvidia.com}

\author{Huck Boon Soon}
\affiliation{%
  \institution{NVIDIA}
  \city{Shenzhen}
  \country{China}
}
\email{hsoon@nvidia.com}

\renewcommand{\shortauthors}{J. Huang, D. Wang, and H. B. Soon}

\begin{abstract}
A timed-out SQL query (\texttt{SQLSTATE 57014}) generated from natural language may already be wrong; rewriting it to run faster can preserve that error. \textsc{IntentGuard} compiles a structural contract $\mathcal{I}_q$ once from the user's question and schema DDL, screens candidate rewrites via millisecond AST analysis ($\IGLatPfi$\,ms median, $104/104$ on \textsc{ContractSemantics-112}), and uses failed checks to guide recovery under a three-call, $15.0$\,s PostgreSQL~16 budget. We formalize precision-aware time-window checks and a per-source bag multiplicity analysis (\texttt{M}) that certifies at-most-once row contribution even when projection hides visible keys and locates the earliest join where the uniqueness proof is lost (\texttt{first\_loss}). These certificates establish selected structural properties, not full equivalence to user intent or omission freedom.

Across shared-prefix PostgreSQL~16 evaluations over public warehouses: (i)~on Cohort~VII ($48$ tasks $\times$ $2$ models), gating raised exact recovery from $71$ to $86/96$ (task-clustered $+15.6$\,pp, $95\%$ CI $[+7.3, +25.0]$\,pp) and cut silent wrong answers from $17$ to $1/96$; all $15$ additional recoveries came from timestamp-and-peer tasks (natural-timeout subset: $33{\to}35/37$; scan-bound Cohort~V tied at $32/60$), outperforming budget-matched PVLDB~2026 verifier adaptations (\textsc{Al\-rashed-RT}/\textsc{SE}); (ii)~in a separate $144$-run three-model trial, \texttt{Hybrid-IG} matched full gating \texttt{F} at $102/144$ ($89/96$ OpenAI) vs.\ $101/144$ for deterministic temporal repair (\texttt{T-DET}) while saving one call and $2.02$--$5.99$\,s on $6$ repairs (and exposing $34/48$ Call-1 abstentions on \texttt{Qwen3-80B}); and (iii)~on a targeted multi-table CTE workload across four public warehouses ($118$ confirmed-timeout runs; $120$ total stress runs), \texttt{F} already detected all $22$ observed fanout errors on \texttt{Qwen3-80B} (while \texttt{4.1-mini} solved $59/59$ confirmed-timeout runs under prompting), \texttt{M} avoided all $60$ Call-2 safe rejections of projected-key checking \texttt{K} ($118/118$ vs.\ $51/118$ strict raw), and controlled Call-3 factorials ($660$ trials across $22$ fanouts) revealed that a general deduplication directive alone drives the observed repair lift (\texttt{E}$=$\texttt{C}$=$\texttt{D}$=66/66$, \texttt{C}$-$\texttt{E}$=0.0$\,pp), while accurate \texttt{first\_loss} prevents the $-81.5$\,pp internal-join penalty of a last-join heuristic.
\end{abstract}

\maketitle

\pagestyle{plain}

\section{Introduction}
\label{sec:intro}

When an LLM-generated analytical query times out, rewriting it for speed does not guarantee a fix for semantic errors already present in the failed SQL. Figure~\ref{fig:running_example} reproduces a Cohort~IV PostgreSQL~16 trace (\texttt{c4\_aw\_15}): asked to count orders from September~1 through September~20, 2013 inclusive, an agent emits a correlated subquery that hits \texttt{SQLSTATE 57014} (\texttt{statement\_timeout} at $420$\,ms) while also writing an off-by-one upper bound \texttt{order\_ts < '2013-09-21'::date + INTERVAL '1 day'} (effectively \texttt{< '2013-09-22'}, including all of September~21). Given the timeout and \texttt{EXPLAIN} plan, plan-only recovery (\texttt{M2}, $3.94$\,s), static SQL linting (\texttt{S0}, $6.13$\,s), and a neutral contract injected into the prompt without symbolic gating (\texttt{M4p}, $10.08$\,s) each decorrelate the slow subquery into a fast join, yet retain the off-by-one date bound and return wrong counts across all four grading instances $D_0$--$D_3$.

Standard query rewriters treat the timed-out query $s_0$ as a trusted specification. Algebraic equivalence provers (\textsc{Cosette}~\cite{chu2017_cosette}, \textsc{SPES}~\cite{zhou2020_spes}) verify query equivalence against a trusted reference (they do not optimize queries themselves), while LLM rewriters (\textsc{R-Bot}~\cite{sun2025_pvldb_rbot}, \textsc{ReSequel}~\cite{fathollahzadeh2026_pvldb_resequel}) speed up slow SQL while preserving equivalence to $s_0$. That target is appropriate when a human engineer authored $s_0$, whereas LLM-synthesized drafts frequently already embed boundary truncation (\texttt{<= 'YYYY-MM-DD'} or \texttt{- INTERVAL '1 second'} on microsecond \texttt{TIMESTAMP(6)} columns), off-by-one date intervals, or $1{:}N$ join fanout masked via \texttt{SUM(DISTINCT)}~\cite{yan1994_eager,chaudhuri1994_groupby_join,lenz1997_summarizability}. Gold-free NL-to-SQL verifiers (\textsc{SQLens}~\cite{gong2025_sqlens} and PVLDB~2026 Round-Trip [\texttt{RT}] and Synthetic Execution [\texttt{SE}]~\cite{alrashed2026_pvldb_verif}) check candidates against the question without gold SQL, but struggle under interactive recovery deadlines ($\le 3$ LLM calls, $\le 15$\,s wall clock). On Cohort~IV with \texttt{gpt-4.1}, the contract critic (\texttt{M3b}) blocks the first candidate in $2$ of $59$ runs and delivers a silently wrong answer in $32$ runs, using an additional inference call.

\textsc{IntentGuard} anchors deadline-bounded recovery to the user's question and schema catalog rather than $s_0$. Upon receiving \texttt{SQLSTATE 57014}, it compiles an immutable structural contract $\mathcal{I}_q$ from $(q, \text{DDL})$ in Call~1 (measured median $1.79$\,s on \texttt{gpt-4.1} in Cohort~VII) and checks each candidate rewrite via \texttt{sqlglot} AST analysis in $\IGLatPfi$\,ms median ($\IGLatPnn$\,ms P99) before scanning the database. Ad-hoc surface checks miss $39$ adversarial SQL bypasses, including CTE-wrapped fanout, child-key CTE grouping, uncorrelated \texttt{EXISTS}, aggregate \texttt{FILTER}, outer-join \texttt{ON} filter leakage, \texttt{ROLLUP} key spoofing, and substring literal collisions. We therefore formalize a sound checked relational fragment $\mathcal{L}_{\text{IG}}$ (\S\ref{sec:formal}) and enforce it fail-closed in a single frozen symbolic verifier.

\paragraph{Contributions and Research Questions.}
We organize \textsc{IntentGuard} around a single deadline-bounded loop---\emph{Compile $\to$ Verify $\to$ Localize $\to$ Hybrid Repair $\to$ Reverify}---making three contributions across five prospective PostgreSQL~16 cohorts (Cohorts~IV--VIII, $\le 3$ calls, $\le 15.0$\,s, three models across two independent model families) and three historical ablation cohorts:
(1)~\emph{Correctness-Target Shift}: anchoring timeout recovery to a question- and DDL-derived structural contract $\mathcal{I}_q$ rather than untrusted $s_0$;
(2)~\emph{Formal Structural Verification (\S\ref{sec:verifier}--\S\ref{sec:cs96})}: soundness proofs for precision-aware temporal interval normalization (Proposition~\ref{prop:temporal}), bottom-up key/multiplicity checking (Proposition~\ref{prop:multiplicity}, Remark~\ref{prop:boundary}), and a per-source bag multiplicity analyzer \texttt{M} over $\mathcal{L}_{\text{src}}$ (Lemma~\ref{lem:persource}, \S\ref{sec:persource_theory}) that decouples visible output superkeys ($K_R$) from per-source at-most-once contribution ($M_R(s)$) and localizes earliest proof loss (\texttt{first\_loss}); and
(3)~\emph{Budget-Aware Hybrid Recovery \& Empirical Boundaries (\S\ref{sec:eval})}: combining Tier-1 deterministic AST date rewriting ($0$ extra LLM calls) with Tier-2 \texttt{first\_loss}-guided LLM repair (\texttt{Hybrid-IG}), evaluated alongside shared-prefix ablations, budget-matched \textsc{Al\-rashed-RT}/\textsc{SE} adaptations, and a $120$-slot zero-timestamp online multiplicity benchmark (Cohort~VIII).
Our evaluation answers three questions:
\textbf{RQ1}~(\S\ref{sec:eval_c6}, Tables~\ref{tab:p12_cohort7}, \ref{tab:date_strong_baseline}, \ref{tab:sota_compare}): holding contract and first rewrite fixed, when does hybrid symbolic gating outperform prompting, deterministic date rewriting, and neural verifiers?
\textbf{RQ2}~(\S\ref{sec:eval_c4}--\S\ref{sec:eval_c6}, Tables~\ref{tab:p12_c4_clean}, \ref{tab:p12_c5_bird}, \ref{tab:nontemporal_2x2}): what does the full checker catch beyond temporal bounds, and at what coverage trade-off?
\textbf{RQ3a}~(selectivity, Tables~\ref{tab:cohort8_online_fm}--\ref{tab:persource_eval}): which safe key-dropping rewrites avoid false rejection under per-source vs.\ projected-key checking?
\textbf{RQ3b}~(diagnostic repair, Tables~\ref{tab:cohort8_online_fm}, \ref{tab:p0b_ablation}): holding detection decisions identical, which structured feedback improves Call-3 repair?

\section{Problem Statement and Real Trace}
\label{sec:problem}

\begin{figure*}[t]
\centering
\footnotesize
\begin{tabular}{@{} >{\raggedright\arraybackslash}p{0.31\textwidth} >{\raggedright\arraybackslash}p{0.34\textwidth} >{\raggedright\arraybackslash}p{0.31\textwidth} @{}}
\toprule
\textbf{(a) Question, PG16 Schema, \& Timed-Out $s_0$} & \textbf{(b) Neutral $\mathcal{I}_q$ \& Drifted $\text{cand}_1$ ($10.08$\,s)} & \textbf{(c) Repaired $s_2$ ($13.90$\,s Total, Exact)} \\
\midrule
\textbf{Real Trace (\texttt{c4\_aw\_15}, \texttt{gpt-4.1}):} \emph{``For orders in \texttt{aw\_headers} with \texttt{status\_code = 5} and \texttt{order\_ts} from Sept 1, 2013 through Sept 20, 2013 inclusive having $\ge 1$ \texttt{'US\_CA'} tax audit and $\ge 1$ \texttt{'Silver'} item above peer-qty avg \texttt{unit\_price}, count distinct orders.''}\newline
\textbf{DDL Keys:} \texttt{aw\_headers(}\underline{\texttt{sales\_order\_id}}\texttt{, order\_ts TIMESTAMP(6))}; $1{:}N$ children \texttt{aw\_details}, \texttt{aw\_tax\_audits}.\newline
\textbf{Turn-1 $s_0$ (\texttt{57014} at $420$\,ms):} Correlated \texttt{EXISTS} hits timeout AND writes off-by-one \texttt{order\_ts < '2013-09-21'::date + INTERVAL '1 day'} (i.e., \texttt{< '2013-09-22'}). &
\textbf{Contract $\mathcal{I}_q$ (Real Call 1):} \texttt{well\_spec=true}, \texttt{entity=aw\_headers(sales\_order\_id)}, \texttt{agg=SCALAR\_AGG}, \texttt{range=[2013-09-01, 2013-09-21)}, \texttt{req=\{status\_code=5\}}.\newline
\textbf{Shared $\text{cand}_1$ (Call 2):} Decorrelates into CTEs and groups by \texttt{sales\_order\_id}, \emph{but inherits $s_0$'s bug} \texttt{order\_ts < '2013-09-21'::date + INTERVAL '1 day'}.\newline
\textbf{Baselines FAIL silently on $D_0$--$D_3$:} \texttt{M2} ($3.94$\,s), static lint \texttt{S0} ($6.13$\,s), and \texttt{M4p} ($10.08$\,s) all deliver off-by-one SQL (\texttt{M3b} abstains at $12.18$\,s).\newline
\textbf{\textsc{IntentGuard} Screen ($\sim 4$\,ms, $0$ DB scans):} Folds \texttt{'2013-09-21'+1d} $\to$ \texttt{'2013-09-22'} and emits \texttt{BLOCK\_DRIFT(altered\_temporal\_window)}. &
\textbf{Repaired $s_2$ (Call 3, total $13.90$\,s $\le 15$\,s):}\newline
\texttt{WITH avg\_unit\_price\_by\_qty AS (SELECT order\_qty, AVG(unit\_price) AS avg\_unit\_price FROM aw\_details GROUP BY order\_qty), qualifying\_orders AS (SELECT DISTINCT d.sales\_order\_id FROM aw\_details d JOIN aw\_products p ON d.product\_id=p.product\_id JOIN avg\_unit\_price\_by\_qty aup ON d.order\_qty=aup.order\_qty WHERE p.color='Silver' AND d.unit\_price>aup.avg\_unit\_price) SELECT COUNT(*) AS num\_orders FROM aw\_headers h WHERE h.status\_code=5 AND h.order\_ts>='2013-09-01' AND h.order\_ts<'2013-09-21' AND EXISTS (SELECT 1 FROM aw\_tax\_audits ta WHERE ta.sales\_order\_id=h.sales\_order\_id AND ta.jurisdiction='US\_CA') AND h.sales\_order\_id IN (SELECT sales\_order\_id FROM qualifying\_orders)}.\newline
\textbf{Outcome:} Exact across all $D_0$--$D_3$ instances. \\
\bottomrule
\end{tabular}
\caption{Annotated Cohort~IV PostgreSQL~16 trace (\texttt{c4\_aw\_15}, with verbatim repaired SQL). Plan-only (\texttt{M2}), static lint (\texttt{S0}), and prompt-only contracts (\texttt{M4p}) all inherit $s_0$'s off-by-one \texttt{'2013-09-21'::date + INTERVAL '1 day'} bug and fail silently on $D_0$--$D_3$ (while \texttt{M3b} abstains); \textsc{IntentGuard} folds the interval algebraically, blocks $\text{cand}_1$ pre-execution, and delivers exact $s_2$ within the $15$\,s deadline.}
\Description{Three-column annotated PostgreSQL 16 recovery trace comparing baselines against IntentGuard on task c4\_aw\_15.}
\label{fig:running_example}
\end{figure*}

\begin{definition}[Relational Schema and Temporal Precision Lattice]
\label{def:schema}
A read-only schema is a triple $\mathcal{S} = (\text{DDL}, \mathcal{K}_{\text{uniq}}, \mathcal{T}_{\text{time}})$, where $\mathcal{K}_{\text{uniq}}(R) \subseteq 2^{\text{Attr}(R)}$ records verified non-null primary/unique key sets for each base relation $R$, and $\mathcal{T}_{\text{time}}: \text{Attr}_{\text{time}} \to \{\texttt{date},\allowbreak\texttt{timestamp\_sec},\allowbreak\texttt{timestamp},\allowbreak\texttt{year\_int},\allowbreak\texttt{month\_int}\}$ maps each temporal attribute to its storage precision: calendar \texttt{DATE} (day granularity), \texttt{TIMESTAMP(0)} (integer seconds), or sub-second \texttt{TIMESTAMP($p$)} with $p \ge 1$ (PostgreSQL default $p=6$, microsecond granularity).
\end{definition}

Given an analytical question $q$, Turn-1 query $s_0$ either finishes within engine deadline $T_{\text{srv}}$ (the fast-path regime) or is cancelled with \texttt{SQLSTATE 57014} at $t_{\text{cancel}} \approx T_{\text{srv}}$ (the timeout-recovery regime).

\paragraph{Real-Clock Recovery Protocol.}
The recovery timer starts at $t = 0$ when PostgreSQL returns \texttt{SQLSTATE 57014} for $s_0$. Every recovery method shares the same call cap $M_{\max} = 3$ (counting contract compilation and neural critique inside $M_{\max}$) and real wall-clock deadline $W_{\max} = 15.0$\,s covering \texttt{EXPLAIN} inspection, all LLM API calls (including Call-1 contract compilation), AST checking, and PostgreSQL candidate execution under the same $T_{\text{srv}}$ that cancelled $s_0$. Any candidate exceeding $W_{\max}$ is marked \texttt{WALL\_DEADLINE\_EXCEEDED}. Offline multi-instance counterfactual grading ($D_0$: base warehouse; $D_1$: microsecond end-of-day boundary rows; $D_2$: filter shock; $D_3$: non-uniform $1{:}N$ multiplicity shock; three instances $D_0, D_2, D_3$ on zero-\texttt{TIMESTAMP} Cohort~V) runs strictly after the online timer stops.

\section{Related Work}
\label{sec:related}

\paragraph{Correctness Targets in Query Rewriting and Verification.}
Existing systems differ primarily in what they treat as the correctness reference (Table~\ref{tab:neighbor_matrix}). Algebraic equivalence provers (\textsc{Cosette}~\cite{chu2017_cosette}, \textsc{SPES}~\cite{zhou2020_spes}) and LLM-guided rewriters (\textsc{R-Bot}~\cite{sun2025_pvldb_rbot}, \textsc{ReSequel}~\cite{fathollahzadeh2026_pvldb_resequel}) assume a trusted input query $s_0$ and enforce $s' \equiv s_0$~\cite{selinger1979_systemr,graefe1993_query,leis2015_good}; if $s_0$ is an LLM draft with a boundary or fanout bug, equivalence preserves that bug. Classical query optimization established sufficient conditions for pushing \texttt{GROUP BY} past joins and guaranteeing OLAP summarizability~\cite{yan1994_eager,chaudhuri1994_groupby_join,lenz1997_summarizability}; \textsc{IntentGuard} adapts bottom-up superkey propagation to verify untrusted LLM rewrites against a question-derived contract. Offline benchmarks grade against distilled test suites with known gold SQL~\cite{yu2018_spider,li2023_bird,lei2024_spider2,zhong2020_testsuite}, which we use only for offline evaluation ($D_0$--$D_3$). At runtime without gold SQL, NL-to-SQL pipelines~\cite{floratou2024_nl2sql_enterprise,pourreza2023_dinsql,gao2024_dailsql,talaei2024_chess,deng2025_2502_00675,li2025_2503_02240,li2025_swesql,chung2025_pvldb_longcontext,qi2026_pvldb_sema,hou2026_pvldb_nl2sqlbench,agarwal2026_pvldb_tkboost} rely on neural critics or selective abstention~\cite{lee2022_ehrsql,lee2024_trustsql}: \textsc{SQLens}~\cite{gong2025_sqlens} audits clauses and sample rows with an LLM (evaluated here via a budget-capped clause/sample critic reproduction under $\le 3$ calls, $\le 15$\,s), and Alrashed et al.~\cite{alrashed2026_pvldb_verif} benchmark Round-Trip Critique (\texttt{RT}) and Synthetic Execution (\texttt{SE}), which we evaluate directly under the identical PostgreSQL~16 recovery protocol in \S\ref{sec:eval_c6} (Table~\ref{tab:neighbor_matrix} summarizes qualitative mechanisms from prior work alongside our measured bounds). Instead of invoking a neural critic on every candidate, \textsc{IntentGuard} compiles $\mathcal{I}_q$ once and screens rewrites symbolically in $\IGLatPfi$\,ms. Separately, our concurrent EA\&B submission~\cite{huang2027_c1_concurrent} (under submission to PVLDB Vol.~20) audits offline test-time compute allocation from all initial drafts across five SQLite benchmarks (and never invokes \textsc{IntentGuard}); by contrast, the present Research paper develops an online PostgreSQL~16 AST contract verifier triggered strictly by cancelled \texttt{SQLSTATE 57014} queries, with disjoint execution trajectories, tables, figures, and research questions.

\begin{table*}[t]
\centering
\caption{Comparison of correctness references, mechanisms, and cost boundaries across SQL rewriters and verifiers.}
\label{tab:neighbor_matrix}
\footnotesize
\resizebox{\textwidth}{!}{%
\begin{tabular}{@{}llllll@{}}
\toprule
\textbf{Approach} & \textbf{Runtime Inputs} & \textbf{Reference Target} & \textbf{Check Mechanism} & \textbf{Per-Candidate Cost} & \textbf{Primary Boundary} \\
\midrule
\textsc{Cosette}~\cite{chu2017_cosette} / \textsc{SPES}~\cite{zhou2020_spes} & $(Q_{\text{ref}}, Q')$, DDL & Bag equiv.\ $Q' \equiv Q_{\text{ref}}$ & Symbolic SMT / algebra & Symbolic check ($0$ LLM) & Requires trusted $Q_{\text{ref}}$ unavailable in NL2SQL \\
\textsc{R-Bot}~\cite{sun2025_pvldb_rbot} / \textsc{ReSequel}~\cite{fathollahzadeh2026_pvldb_resequel} & Slow $s_0$, DDL, stats & Speedup s.t.\ $s' \equiv s_0$ & Rules / solver + sample & Sample scan + LLM & Preserves $s_0$'s scope or fanout bugs if $s_0 \not\equiv q$ \\
\textsc{SQLens}~\cite{gong2025_sqlens} (repro) & $(q, s')$, DDL, rows & NL question $q$ & LLM clause/result critic & $1$ DB exec + $1$ LLM & Accepts plausible non-empty wrong aggregates \\
Alrashed-\texttt{RT}~\cite{alrashed2026_pvldb_verif} & $(q, s')$, DDL & NL question $q$ & SQL$\to$NL back-translation & $1$--$2$ LLM calls & Reads \texttt{<= 'YYYY-MM-DD'} as inclusive (\S\ref{sec:eval_c6}) \\
Alrashed-\texttt{SE}~\cite{alrashed2026_pvldb_verif} & $(q, s')$, DDL & NL question $q$ & LLM toy DB + unit test & $1$--$2$ LLM + sandbox & Toy value errors \& wait ($0$ DDL errs in \S\ref{sec:eval_c6}) \\
\textbf{\textsc{IntentGuard}} & $(q, s_0)$, DDL, $\mathcal{K}_{\text{uniq}}$ & Structural contract $\mathcal{I}_q$ & $1{\times}\mathcal{I}_q$ + $\IGLatPfi$\,ms AST & $\IGLatPfi$\,ms ($0$ DB scans) & Structural fragment $\mathcal{L}_{\text{IG}}$; Remark~\ref{prop:boundary} boundaries \\
\bottomrule
\end{tabular}}
\end{table*}

\paragraph{Database Workload Governance and Security.}
Admission control, concurrency caps, query-cost estimation, and self-tuning workload management~\cite{ioannidis1991_histograms,hsu2001_workload,chaudhuri2007_selftuning,krompass2007_workload,duggan2011_performance,pavlo2017_selfdriving,verbitski2017_aurora,taft2020_cockroachdb,marcus2019_neo} protect database engines from resource overload, while query modification, RBAC, distributed tracing, provenance, and prompt-injection defenses~\cite{stonebraker1974_access,sandhu1996_rbac,sigelman2010_dapper,cheney2009_provenance,greshake2023_ipi,pedro2023_prompt2sql,debenedetti2025_camel} govern access and attribution. Section~\ref{sec:sys_attr} separates native concurrency and timeout controls from \texttt{EXPLAIN} cost gates and comment-tagged watchdogs.

\section{Contract Representation and Formal Verification}
\label{sec:intentguard}

\subsection{Recovery Loop and Structural Contract}
\label{sec:verifier}

\begin{figure}[t]
\centering
\resizebox{\columnwidth}{!}{%
\begin{tikzpicture}[
    box/.style={draw, rounded corners=2pt, fill=blue!6, align=center, font=\scriptsize, inner sep=2.8pt, minimum height=0.78cm},
    gbox/.style={draw, rounded corners=2pt, fill=teal!10, align=center, font=\scriptsize, inner sep=2.8pt, minimum height=0.78cm},
    arr/.style={-{Stealth[length=1.7mm]}, semithick}
]
\node[box, fill=red!8, minimum width=1.45cm] (t0) at (0,0) {\textbf{$t{=}0$: \texttt{57014}}\\$s_0 > T_{\text{srv}}$};
\node[gbox, minimum width=1.75cm] (ig0) at (1.82,0) {\textbf{Call 1}\\$(q,\text{DDL}) \to \mathcal{I}_q$};
\node[box, minimum width=1.65cm] (gen) at (3.74,0) {\textbf{Call 2/3}\\Rewrite $s$};
\node[gbox, minimum width=1.75cm] (ig1) at (5.65,0) {\textbf{AST Screen ($\IGLatPfi$\,ms)}\\\texttt{EXEC}/\texttt{BLOCK}};
\node[box, minimum width=1.35cm] (db) at (7.40,0) {\textbf{PG16}\\RO Pool};
\draw[arr] (t0) -- (ig0);
\draw[arr] (ig0) -- (gen);
\draw[arr] (gen) -- (ig1);
\draw[arr] (ig1) -- (db);
\draw[arr, dashed] (ig1.south) -- ++(0,-0.32) -| node[pos=0.25, below, font=\tiny]{violation diagnostic ($0$ DB scans; $\mathcal{I}_q$ reused)} (gen.south);
\end{tikzpicture}}
\caption{Post-timeout recovery loop: contract $\mathcal{I}_q$ is compiled once in Call~1 (neutral inclusive phrasing) and reused to screen candidate rewrites (Calls~2--3) symbolically before execution within $W_{\max}$.}
\Description{Flow diagram of the IntentGuard post-timeout recovery loop from SQLSTATE 57014 through Call 1 contract compilation, Calls 2-3 rewrite generation, AST screening, and PostgreSQL 16 read-only pool execution.}
\label{fig:p12_arch}
\end{figure}

\begin{definition}[Question-Grounded Structural Contract \& Checked Fragment $\mathcal{L}_{\text{IG}}$]
\label{def:contract}
Figure~\ref{fig:p12_arch} summarizes the recovery loop. Given $(q, \mathcal{S})$, Call~1 compiles an immutable eight-field contract
{\small\[
\mathcal{I}_q = (\texttt{well\_spec}, e_{\text{tbl}}, e_{\text{pk}}, \alpha_{\text{kind}}, G, \tau_{\text{scope}}, [L^*, U^*), F_{\text{req}}),
\]}
where $\texttt{well\_spec}$ flags undefined subjective cutoffs; $(e_{\text{tbl}}, e_{\text{pk}})$ identifies the counted or aggregated entity table and key; $(\alpha_{\text{kind}}, G)$ specifies scalar, grouped, or top-$k$ grain; $[L^*, U^*) = [d_1, d_2{+}1\text{ day})$ is the half-open calendar window when $\tau_{\text{scope}} = \texttt{BOUNDED}$; and $F_{\text{req}} = \{(c_i, \text{op}_i, v_i)\}$ keeps only column-literal filters whose literal $v_i$ is lexically grounded in $q$.

The \emph{checked relational fragment} $\mathcal{L}_{\text{IG}}$ consists of read-only \texttt{SELECT} queries (with optional non-recursive \texttt{WITH} CTEs, derived subqueries, correlated \texttt{EXISTS}/\allowbreak\texttt{IN} semi-joins, and deduplicating \texttt{UNION}/\allowbreak\texttt{INTERSECT}) excluding DML/DDL, sampling (\texttt{TABLESAMPLE}/\allowbreak\texttt{RANDOM}), inner \texttt{LIMIT}, \texttt{OFFSET}, \texttt{FETCH}, \texttt{SELECT DISTINCT ON}, aggregate \texttt{FILTER (WHERE ...)}, \texttt{ROW\_NUMBER} window slicing, \texttt{UNION ALL}, \texttt{EXCEPT}, \texttt{RIGHT}/\allowbreak\texttt{FULL OUTER JOIN}, and \texttt{ROLLUP}/\allowbreak\texttt{CUBE}/\allowbreak\texttt{GROUPING SETS} key generation. Queries outside $\mathcal{L}_{\text{IG}}$ fail closed with \texttt{CLARIFY\_ABSTAIN} or \texttt{BLOCK\_DRIFT}.
\end{definition}

\begin{algorithm}[t]
\caption{\textsc{IntentGuard} Screening and Recovery}
\label{alg:intentguard}
\footnotesize
\begin{algorithmic}[1]
\REQUIRE Question $q$, schema $\mathcal{S} = (\text{DDL}, \mathcal{K}_{\text{uniq}}, \mathcal{T}_{\text{time}})$, timed-out $s_0$, cap $M_{\max}$, deadline $W_{\max}$.
\STATE Compile $\mathcal{I}_q$ from $(q, \text{DDL})$ ($1$ call, real clock); if $\neg\mathcal{I}_q.\texttt{well\_spec}$ \textbf{return} \texttt{CLARIFY\_ABSTAIN}
\WHILE{used calls $< M_{\max}$ \textbf{and} $W_{\max} - t_{\text{elapsed}} > 0.3$\,s}
    \STATE Generate candidate $s$ given \texttt{EXPLAIN}, neutral $\mathcal{I}_q$, and prior violation ($+1$ call)
    \STATE Parse AST $\mathcal{A}$ via \texttt{sqlglot}; enforce AST-only read-only policy, $\mathcal{L}_{\text{IG}}$ exclusions, unrequested \texttt{SUM|AVG(DISTINCT)}, and outer grain $(\alpha_{\text{kind}}, G)$ (resolving \texttt{GROUP BY} ordinals/aliases)
    \STATE Compute reachable block DAG from outer \texttt{SELECT} (excluding unused CTEs and outer-join \texttt{ON} clauses); extract positive conjunctive predicates $\mathcal{C}^+$ and negated/disjunctive clauses $\mathcal{C}^{\neg,\vee}$
    \STATE Fold PG intervals per column precision; check per-column temporal interval $I_c(\mathcal{C}^+, \mathcal{T}_{\text{time}}(c)) = [L^*, U^*)$ (rejecting sub-day shifts, strict \texttt{>}, cross-column merges, and \texttt{-1s} on \texttt{TIMESTAMP(6)})
    \STATE Check exact/numeric retention of $F_{\text{req}}$ in $\mathcal{C}^+$ (no substring match), boolean-flag literal grounding for \texttt{0/1}, and bottom-up multiplicity $\textsc{CheckMult}$ (frozen \texttt{F} assumes same-domain non-lossy join keys without DDL numeric type checking; opt-in \texttt{M} over $\mathcal{L}_{\text{src}}$, \S\ref{sec:persource_theory}, enforces DDL key-type compatibility and emits \texttt{first\_loss}; \texttt{OUT} retains \texttt{F}'s verdict without \texttt{M} certification)
    \IF{admissible (\texttt{ADMISSIBLE\_EXEC})}
        \STATE Execute $s$ on read-only PG16 pool under $\text{Cap}$ and $T_{\text{srv}}$; if succeeded within $W_{\max}$ \textbf{return} \texttt{DELIVER}$(s)$
    \ELSIF{\texttt{Hybrid-IG} enabled \textbf{and} temporal-only violation on a unique positive conjunctive column (no \texttt{OR}/\texttt{NOT}/timezone/relative date)}
        \STATE \textbf{Tier-1 Repair ($0$ LLM calls):} Rewrite target predicate to $[L^*, U^*)$; re-verify Steps~4--7; if admissible and PG16 succeeds within $W_{\max}$ \textbf{return} \texttt{DELIVER}$(s_{\text{det}})$
    \ENDIF
    \STATE \textbf{Tier-2 Repair:} Attach violation code (and \texttt{first\_loss} join/alias/keys for multiplicity faults) for next LLM retry
\ENDWHILE
\RETURN \texttt{CLARIFY\_ABSTAIN} (or \texttt{WALL\_DEADLINE\_EXCEEDED} if $t_{\text{elapsed}} > W_{\max}$)
\end{algorithmic}
\end{algorithm}

\subsection{Formal Soundness and Boundary Analysis}
\label{sec:formal}

An unhardened outer-block checker (\textsc{Outer-Only}) suffered $39$ adversarial SQL soundness bypasses (\S\ref{sec:cs96}): skipping multiplicity checks whenever the outer \texttt{SELECT} had no direct \texttt{JOIN} (allowing CTE-wrapped fanout \texttt{WITH fo AS (\ldots\ JOIN \ldots)} \texttt{SELECT SUM(subtotal) FROM fo}), clearing multiplicity after CTE \texttt{GROUP BY}/\texttt{DISTINCT} over child keys, folding \texttt{LEFT JOIN ON} or uncorrelated \texttt{EXISTS} predicates into global \texttt{WHERE} filters, allowing non-key peer-lookup CTEs or secondary temporal columns to spoof date bounds, collapsing qualified \texttt{GROUP BY p.id, b.id} to bare \texttt{id}, permitting tautological self-equalities \texttt{h.id = h.id}, matching \texttt{status\_code = 5} as a substring of \texttt{50}, and ignoring \texttt{FILTER}/\texttt{OFFSET}/\texttt{FETCH}/\texttt{DISTINCT ON}. Algorithm~\ref{alg:intentguard} closes these gaps through three invariants.

\begin{proposition}[Precision-Aware Temporal Interval Soundness]
\label{prop:temporal}
Let $Q \in \mathcal{L}_{\text{IG}}$ be admitted by \textsc{IntentGuard} (Algorithm~\ref{alg:intentguard}) under a bounded contract $\tau_{\text{scope}} = \texttt{BOUNDED}$ with target half-open day interval $[L^*, U^*) = [d_1, d_2{+}1)$, where the bounded window targets a calendar-date or timestamp column ($\mathcal{T}_{\text{time}}(c)$ is \texttt{date}, \texttt{timestamp\_\allowbreak sec}, or \texttt{timestamp}; integer-encoded \texttt{year\_\allowbreak int} and \texttt{month\_\allowbreak int} predicates fall outside day-interval normalization). Then there exists a reachable entity-population-filtering column $c$ of that precision appearing in positive conjunctive \texttt{WHERE}, inner \texttt{JOIN}, or correlated \texttt{EXISTS} clauses over row-preserving or entity/PK-preserving blocks (not inside aggregated non-PK peer-lookup CTEs, \texttt{OR}/\texttt{NOT}, or outer-join \texttt{ON}), under naive local calendar timestamps (no timezone re-interpretation) and the explicit date coercions checked by Algorithm~\ref{alg:intentguard} (\texttt{c::date}, \texttt{DATE(c)}, \texttt{DATE\_TRUNC('day', c)}, and constant day/second intervals), such that: (i)~for every non-\texttt{NULL} value $x$ representable in the domain of $\mathcal{T}_{\text{time}}(c)$---including exact midnight $d_1\;\texttt{00:00:00}$ and, when $\mathcal{T}_{\text{time}}(c)=\texttt{timestamp}$ ($p \ge 1$), fractional-second instants such as $d_2\;\texttt{23:59:59.500000}$ (fractional seconds are outside \texttt{DATE} and \texttt{TIMESTAMP(0)})---the normalized predicate on $c$ evaluates to \texttt{TRUE} iff $x \in [L^*, U^*)$ (SQL three-valued \texttt{UNKNOWN} on \texttt{NULL} is distinct from verifier abstention \texttt{UNKNOWN}); and (ii)~no secondary constrained temporal column $c' \neq c$ imposes an unauthorized narrower interval. Proposition~\ref{prop:temporal} certifies the interval predicate over representable non-null values on the analyzed columns, not the choice of business-date column (e.g., \texttt{order\_ts} vs.\ \texttt{ship\_ts}) or the qualifying entity population.
\end{proposition}
\begin{proof}
Algorithm~\ref{alg:intentguard} partitions reachable positive conjuncts into entity-population-filtering conjuncts $\mathcal{C}^+_{\text{pop}}$ and all reachable conjuncts $\mathcal{C}^+_{\text{all}}$, excluding unused CTEs, outer-join \texttt{ON} clauses, \texttt{LEFT}-only CTEs, uncorrelated \texttt{EXISTS} subqueries (which test table non-emptiness rather than row membership), and aggregated peer-lookup CTEs whose projection contains an aggregate without preserving $e_{\text{pk}}$ or a catalog primary key. It immediately fails closed (\texttt{BLOCK\_DRIFT}) if any temporal column appears in $\mathcal{C}^{\neg,\vee}$, and rejects \texttt{FILTER (WHERE ...)}, \texttt{OFFSET}, \texttt{FETCH}, and \texttt{DISTINCT ON}. Because bounds are tracked independently in $\text{st}[c]$ per column $c$, predicates on two distinct columns $c_1 \neq c_2$ never merge. For each comparison on $c$ with literal $(d, \text{hms}, \text{frac})$:
(i)~on \texttt{DATE} or explicit date-coercion (\texttt{c::date}, \texttt{DATE(c)}, \texttt{DATE\_TRUNC('day', c)}), closed \texttt{<= d} includes all instants on day $d$, so mapping to $< d{+}1$ is exact;
(ii)~on \texttt{TIMESTAMP(0)} (\texttt{timestamp\_sec}), whose domain contains only integer seconds, \texttt{<= d 23:59:59} (including folded \texttt{'d' + INTERVAL '1 day' - INTERVAL '1 second'}) contains every domain element before $(d{+}1)\;\texttt{00:00:00}$, so mapping to $< d{+}1$ is exact;
(iii)~on sub-second \texttt{TIMESTAMP($p$)} ($p \ge 1$), any \texttt{- INTERVAL '1 second'}, bare \texttt{<= d}, \texttt{<= d 23:59:59}, non-midnight \texttt{hms} shift, or strict \texttt{> d} sets an explicit error flag (\texttt{midnight\_trunc}, \texttt{subday\_shift}, or \texttt{strict\_gt\_drop}) and is rejected; only \texttt{>= d1 [00:00:00]} and \texttt{< (d2+1) [00:00:00]} (or exact date-coercions) normalize to $[d_1, d_2{+}1)$. Admission requires a column $c \in \mathcal{C}^+_{\text{pop}}$ with $\text{st}[c].\text{low} = L^*$, $\text{st}[c].\text{high} = U^*$, no error flags, and every secondary constrained column $c' \neq c$ also matching $[L^*, U^*)$.
\end{proof}

\begin{proposition}[Bottom-Up Key and Entity-Multiplicity Soundness in $\mathcal{L}_{\text{IG}}$]
\label{prop:multiplicity}
For every query $Q \in \mathcal{L}_{\text{IG}}$ over a schema instance satisfying $\mathcal{K}_{\text{uniq}}$ under key-preserving (same-domain, non-lossy) equi-join equality (the frozen base checker \texttt{F} assumes same-domain join keys and does not inspect DDL numeric types; cross-type checking is added in extension \texttt{M}, \S\ref{sec:persource_theory}), let $\textsc{CheckMult}$ recursively assign to every reachable subexpression (base table, CTE, or derived subquery) $E$ a tuple $(\widehat{\mathcal{K}}(E), \text{oneRow}(E), \mathcal{L}_E, \mathcal{M}_E)$ representing propagated superkeys, $1$-row scalar-aggregate flag, output-column base lineage, and already-multiplied base entity tables. If \textsc{IntentGuard} returns \texttt{ADMISSIBLE\_EXEC}, then:
\begin{enumerate}
    \item \emph{Superkey Soundness:} Every $K \in \widehat{\mathcal{K}}(E)$ is a valid superkey of $E$ on every database instance satisfying $\mathcal{K}_{\text{uniq}}$ (with $K = \emptyset$ implying $|E| \le 1$).
    \item \emph{Aggregate Multiplicity Soundness (Single-Origin Subexpressions):} For every admitted non-\texttt{DISTINCT} \texttt{SUM}/\texttt{AVG} over expression $e$, every \texttt{COUNT(*)} or \texttt{COUNT(1)} in any reachable \texttt{SELECT} block (outer, CTE-nested, grouped, or scalar-subquery), and every outer non-\texttt{DISTINCT} \texttt{COUNT($c$)}, whenever every fanned subexpression in the block carries a unique base origin $\text{origin}(a) \neq \bot$ (excluding two-hop fanout over an unaggregated multi-table joined CTE, Remark~\ref{prop:boundary}(iv)), each tuple of the aggregate's protected target entity---the base origin of columns in $e$ for \texttt{SUM}/\texttt{AVG}($e$), the unique non-nullable target entity alias for \texttt{COUNT(*)}/\texttt{COUNT(1)}, and the unfanned target entity (excluding child-column counting when fanned) for outer \texttt{COUNT($c$)}---contributes multiplicity at most $1$ to the aggregate input multiset (other non-measured relations in the join need not be unmultiplied).
\end{enumerate}
\end{proposition}
\begin{proof}
We proceed by structural induction over the acyclic CTE/subquery DAG of $Q \in \mathcal{L}_{\text{IG}}$.

\emph{Base case:} Every base table $R$ starts with catalog keys $\widehat{\mathcal{K}}(R) = \mathcal{K}_{\text{uniq}}(R)$, $\text{oneRow}(R)=\text{false}$, $\mathcal{L}_R[c]=\{(R,c)\}$, and $\mathcal{M}_R = \emptyset$, satisfying~(1).

\emph{Join-chain induction:} Inside a \texttt{SELECT} block $S$ with join chain $R_0 \bowtie_1 R_1 \dots \bowtie_m R_m$, maintain the set $\mathcal{P}_j$ of qualified superkeys over active aliases $A_j = \{a_0, \dots, a_j\}$. At step $j$ joining prefix $P_{j-1}$ with alias $a_j$ ($R_j$):
only strictly cross-side, distinct-alias ($a_l \in A_{j-1}, a_r = a_j, a_l \neq a_r$) positive conjunctive equalities are extracted (rejecting self-equalities \texttt{h.id=h.id} and negated/\texttt{OR} join conditions). For an inner join, both \texttt{ON} and outer \texttt{WHERE} equalities apply; for a \texttt{LEFT JOIN}, \emph{only} that step's \texttt{ON} equalities apply (preventing outer \texttt{ON} leakage into earlier joins), and \texttt{RIGHT}/\texttt{FULL} joins are rejected.
Let $u_P \iff \exists K \in \mathcal{P}_{j-1}$ covered by left join columns, and $u_j \iff \text{oneRow}(R_j) \lor (\exists K \in \widehat{\mathcal{K}}(R_j)$ covered by right join columns$)$.
If $u_j$ holds, each row of $P_{j-1}$ matches at most one row of $R_j$, preserving every key in $\mathcal{P}_{j-1}$ and keeping $A_{j-1}$ unmultiplied; otherwise $\textsc{CheckMult}$ adds all of $A_{j-1}$ to $\text{fanned}$. Symmetrically, if $u_P$ holds (for inner joins), each row of $R_j$ matches at most one row of $P_{j-1}$, preserving $\widehat{\mathcal{K}}(R_j)$; otherwise $a_j$ is added to $\text{fanned}$. When neither holds on an inner join, the product key $\{K_P \cup K_R\}$ is a valid superkey of $P_{j-1} \bowtie R_j$. On a \texttt{LEFT JOIN}, $a_j$ is recorded in $\text{nullable}$ and its keys are not promoted.

\emph{Projection, grouping, and set operators:}
If $S$ has \texttt{GROUP BY} without \texttt{ROLLUP}/\texttt{CUBE}/\texttt{GROUPING SETS}, $\textsc{CheckMult}$ maps each grouping expression using qualified $(\text{alias}, \text{col})$ pairs (or $1$-based ordinals) to projected output columns and adds the key only if all grouping items map injectively without bare-name collision (closing \texttt{GROUP BY p.id, b.id} collapse); because a grouped query emits at most one row per distinct grouping tuple, this key is a strict superkey.
If $S$ has \texttt{SELECT DISTINCT}, the full projected tuple is a superkey; if $S$ is an ungrouped scalar aggregate, $|S| \le 1$ so $\text{oneRow}(S)=\text{true}$ and $\emptyset \in \widehat{\mathcal{K}}(S)$.
Otherwise, a prefix superkey $K \in \mathcal{P}_m$ propagates to $\widehat{\mathcal{K}}(S)$ iff every $(a,c) \in K$ is projected as a plain unmodified column. Deduplicating \texttt{UNION}/\texttt{INTERSECT} yields the full projected key; \texttt{UNION ALL} and \texttt{EXCEPT} are excluded from $\mathcal{L}_{\text{IG}}$. Every block computes $\mathcal{M}_{\text{raw}} = \bigcup_a \mathcal{M}_{R_a} \cup \{\text{origin}(a) : a \in \text{fanned},\,\text{origin}(a) \neq \bot\}$ (where a CTE whose non-scalar inputs span a single base table inherits that origin, whereas a multi-table joined CTE carries composite origin $\bot$, defining Remark~\ref{prop:boundary}(iv)) and every projected expression $e$ inherits the union of base-table origins of all columns appearing in $e$. A deduplicating \texttt{GROUP BY} or \texttt{SELECT DISTINCT} block clears an entity $R \in \mathcal{M}_{\text{raw}}$ from $\mathcal{M}_S$ \emph{if and only if} either (a)~$R$ has zero columns in the projected lineage of $S$ (so $R$ acted solely as an existence filter producing unique parent keys), or (b)~an output superkey $K_{\text{out}} \in \widehat{\mathcal{K}}(S)$ has lineage strictly inside $\{R\}$ (zero child or other-table columns) and covers a catalog superkey in $\mathcal{K}_{\text{uniq}}(R)$, which closes child-key CTE grouping (\texttt{GROUP BY h.id, d.detail\_id}).

\emph{Aggregate verification:} For every non-\texttt{DISTINCT} \texttt{SUM}/\texttt{AVG}($e$) in $S$'s \texttt{SELECT} or \texttt{HAVING}, if $e$ contains no columns (\texttt{SUM(1)}), admission requires $\text{fanned} = \emptyset \land \mathcal{M}_{\text{raw}} = \emptyset$; otherwise every column in $e$ must resolve uniquely to an alias $a \notin \text{fanned}$ whose lineage origins are disjoint from $\mathcal{M}_{\text{raw}}$. For \texttt{COUNT(*)} or \texttt{COUNT(1)}, admission requires the target entity alias $a$ to be unique (no unguarded self-join ambiguity), not in $\text{nullable}$ (no \texttt{LEFT JOIN} NULL-padding), with $a \notin \text{fanned}$ and $\text{origin}(a) \notin \mathcal{M}_{\text{raw}}$; for outer non-\texttt{DISTINCT} \texttt{COUNT($c$)}, $c$ must additionally not count a child table when the target entity is fanned. Because $\textsc{CheckMult}$ runs on \emph{every} reachable \texttt{SELECT} block (including CTEs, derived tables, and scalar subqueries, even when the outer block has zero joins), under the stated single-origin and equality assumptions, each row of the protected entity contributes at most once to the input of each covered aggregate; other joined sources need not satisfy this bound.
\end{proof}

\begin{remark}[Scope and Incompleteness of the Verifier]
\label{prop:boundary}
\textsc{IntentGuard} certifies structural admissibility within $\mathcal{L}_{\text{IG}}$, not full query-to-question semantic equivalence. Four classes of errors remain outside the frozen verifier's symbolic guarantee:
(i)~\emph{Same-literal operator and arithmetic mutations} (e.g., \texttt{status\_code < 5}, \texttt{SUM(subtotal * 5)}, or swapping \texttt{AVG} for \texttt{MIN} inside a peer subquery, measured in C6 of Table~\ref{tab:contract_sem96});
(ii)~\emph{Domain-column swaps at valid multiplicity} (selecting a wrong numeric attribute from an unmultiplied relation with $\mathcal{M}_E = \emptyset$);
(iii)~\emph{Call-1 contract compilation errors}, where a weaker compiler LLM emits an erroneous date bound (e.g., leap-year end date) or overly conservative \texttt{well\_spec = false} abstention (observed on all $6$ \textsc{Olist} clean $N{:}1$ [\texttt{G4}] tasks under \texttt{4.1-mini} in Cohort~VII, \S\ref{sec:eval_c6}); and
(iv)~\emph{Two-hop fanout over multi-table joined CTEs}, where an unaggregated CTE joining $\ge 2$ base tables carries composite origin $\bot$ and is later fanned in a downstream join (observed once across all prospective cohorts on Cohort~V \texttt{c5\_f1\_pts\_14} under \texttt{4.1-mini}, addressed within the restricted fragment of \S\ref{sec:persource_theory} by tracking multiplicity separately for each source occurrence).
\end{remark}

\subsection{Per-Source Multiplicity Extension and Earliest-Loss Localization}
\label{sec:persource_theory}

A set of source names identifies which relations occur in a joined CTE, but does not by itself record whose rows may repeat. Suppose two order lines in the same region each have \texttt{amount = 100}: projecting only \texttt{(amount, region\_id)} produces two visually identical rows whose valid sum is $200$; joining a key-unique \texttt{regions(id)} preserves $200$, joining a $1{:}2$ \texttt{region\_events(region\_id, ev\_id)} inflates it to $400$, and \texttt{SUM(DISTINCT amount)} collapses the two valid lines to $100$. We therefore propagate two distinct facts: which visible output slots form a superkey ($K_R$) and, for each measured source occurrence $s$, whether one base row can contribute more than once to the aggregate input ($M_R(s)$). Assuming \texttt{orders(id)} and \texttt{regions(id)} are catalog keys while \texttt{lines.oid} is a many-to-one foreign key, projecting \texttt{(l.amount, o.region\_id)} drops \texttt{lines.id}, so $K_{\texttt{x}}=\emptyset$, yet every row of \texttt{lines} contributes at most once across \texttt{regions} whereas swapping \texttt{regions} to non-unique \texttt{region\_events(region\_id, ev\_id)} breaks the proof. Blanket CTE rejection (\texttt{B}), coarse single-bit taint (\texttt{Coarse}), and projected-key-only checking (\texttt{K}) all reject the safe \texttt{regions} query. Figure~\ref{fig:persource_walkthrough} illustrates both paths and the resulting Call-3 repair, Lemma~\ref{lem:separation} formalizes the separation, and Table~\ref{tab:m_states} summarizes each return status and guarantee boundary.

\begin{figure}[t]
\centering
\resizebox{\columnwidth}{!}{%
\begin{tikzpicture}[
    node distance=0.22cm and 0.25cm,
    sbox/.style={draw=teal!70!black, rounded corners=2pt, fill=teal!7, align=center, font=\scriptsize, inner sep=2.5pt},
    ubox/.style={draw=red!75!black, rounded corners=2pt, fill=red!7, align=center, font=\scriptsize, inner sep=2.5pt},
    nbox/.style={draw=gray!70, rounded corners=2pt, fill=gray!8, align=center, font=\scriptsize, inner sep=2.5pt},
    arr/.style={-{Stealth[length=4pt]}, thick}
]
\node[nbox] (cte) {\textbf{CTE \texttt{x}}: \texttt{lines l $\bowtie$ orders o} (PK \texttt{o.id}) $\to$ projects \texttt{(l.amount, o.region\_id)} $\Rightarrow K_{\texttt{x}}=\emptyset$, $M_{\texttt{x}}(\texttt{l})=\texttt{ONE}$};
\node[sbox, below left=0.26cm and -2.15cm of cte] (safe) {\textbf{Safe:} $\bowtie$ \texttt{regions r} (\underline{\texttt{id}}) $\Rightarrow M(\texttt{l})=\texttt{ONE}$\\\texttt{K}: \textbf{Reject} ($K_{\text{out}}=\emptyset$) $\mid$ \texttt{M}: \textbf{PROVED}};
\node[ubox, below right=0.26cm and -2.15cm of cte] (bad) {\textbf{Proof Loss:} $\bowtie$ \texttt{region\_events e} (match \texttt{[region\_id]})\\Uncovered \texttt{ev\_id} $\Rightarrow$ \texttt{MAY\_REPEAT}; \texttt{first\_loss}=\texttt{outer/join\_1}};
\node[nbox, below=1.22cm of cte, text width=8.6cm] (rep) {\textbf{Call-3 Repair:} \texttt{first\_loss=join\_1} opposite \texttt{e} (key \texttt{[region\_id,ev\_id]}) $\to$ \texttt{SELECT DISTINCT region\_id} $\to$ re-verify $M(\texttt{l})=\texttt{ONE}$};
\draw[arr, teal!70!black] (cte.south west) -- (safe.north);
\draw[arr, red!75!black] (cte.south east) -- (bad.north);
\draw[arr, gray!70] (bad.south) -- (rep.north east);
\end{tikzpicture}}
\caption{Per-source walkthrough: dropping \texttt{lines.id} clears $K_{\texttt{x}}$ yet preserves $M(\texttt{lines})=\texttt{ONE}$ across key-unique \texttt{regions} (left); swapping to \texttt{region\_events} loses the upper-bound proof at \texttt{outer/join\_1} (right, \texttt{MAY\_REPEAT} $\neq$ confirmed runtime duplicates; \texttt{ONE} does not certify no omitted rows).}
\Description{Two-branch walkthrough diagram contrasting safe key-dropping join to regions against proof-loss join to region_events and Call-3 deduplication repair.}
\label{fig:persource_walkthrough}
\end{figure}

\begin{table}[t]
\centering
\caption{Guarantee boundaries of per-source analyzer \texttt{M} return states (combined gate \texttt{F}+\texttt{M} never flips prior rejections from frozen \texttt{F}).}
\label{tab:m_states}
\footnotesize
\resizebox{\columnwidth}{!}{%
\begin{tabular}{@{}lll@{}}
\toprule
\textbf{State / Field} & \textbf{What It Certifies} & \textbf{What It Does \emph{Not} Establish} \\
\midrule
\texttt{ONE} (\texttt{PROVED}) & Source $s$ contributes $\le 1$ row per base row & No omitted rows (completeness) or right column \\
\texttt{MAY\_REPEAT} (\texttt{UNPROVEN}) & Upper bound cannot be proved ($\to$\,\texttt{BLOCK\_DRIFT}) & Runtime duplicates exist on current instance \\
\texttt{first\_loss} & Earliest AST join where proof for $s$ is lost & PG physical execution order or duplicate witness \\
\texttt{OUT} & Outside $\mathcal{L}_{\text{src}}$; retains frozen \texttt{F} verdict & Added verification beyond frozen \texttt{F} \\
\texttt{UNKNOWN} & Unresolved/lossy/cap exceeded ($\to$\,\texttt{CLARIFY\_ABSTAIN}) & Candidate SQL is proven wrong \\
\bottomrule
\end{tabular}}
\end{table}

\begin{lemma}[Separation of Visible Keys from Source Multiplicity]
\label{lem:separation}
Let \texttt{lines(id, amount)} have primary key \texttt{id} and non-unique \texttt{amount}, and let \texttt{events(ev\_id, lid)} be a non-unique child relation. Consider $A$: \texttt{WITH x AS (SELECT l.amount FROM lines l) SELECT SUM(x.amount) FROM x} and $B$: \texttt{WITH x AS (SELECT l.amount FROM lines l JOIN events e ON l.id = e.lid) SELECT SUM(x.amount) FROM x}. Both $A$ and $B$ yield identical empty visible superkeys ($K_{\texttt{x}}=\emptyset$) and identical measure-column lineage (\texttt{x.amount} $\leftarrow$ \texttt{lines.amount}), yet $A$ preserves $\mu_{\texttt{x}}(D,\texttt{l},t) \le 1$ on every legal instance whereas $B$ yields $\mu_{\texttt{x}}(D,\texttt{l},t) = 2$ whenever one line matches two events. Consequently, any static summary observing only final visible superkeys and column lineage cannot separate $A$ from $B$ (without claiming impossibility for analyses retaining full internal query structure).
\end{lemma}

\begin{definition}[Extension Fragment $\mathcal{L}_{\text{src}}$ and Per-Source State]
\label{def:lsrc}
The checked extension fragment $\mathcal{L}_{\text{src}}$ comprises read-only \texttt{SELECT} queries over resolved catalog relations (default \texttt{public} schema, verified non-null keys $\mathcal{K}_{\text{uniq}}$) built from: base table scans; acyclic single-reference non-recursive \texttt{WITH} CTEs (under standard PostgreSQL prior-declaration lexical scoping) and derived subqueries, with optional positional column-alias lists over explicitly ordered projections; plain bound column projections and aliases (or \texttt{*}); positive conjunctive filters whose direct column references all resolve against bound aliases; type-compatible \texttt{INNER} equi-joins (via \texttt{ON}, \texttt{WHERE}, or \texttt{USING} with qualified downstream references---unqualified merged \texttt{USING} projections fail closed as \texttt{UNKNOWN}---where join equality preserves distinctness of the matched key domain, excluding lossy cross-type numeric coercion such as \texttt{bigint} vs.\ \texttt{float8}); standalone right-side single-table \texttt{SELECT DISTINCT} or non-\texttt{ROLLUP}/\allowbreak\texttt{CUBE}/\allowbreak\texttt{GROUPING SETS} \texttt{GROUP BY} key-only lookup subqueries projecting only plain columns and standard scalar aggregates (\texttt{SUM}/\texttt{AVG}/\texttt{COUNT}/\texttt{MIN}/\texttt{MAX}, with no inner joins, \texttt{HAVING}, \texttt{LIMIT}, \texttt{OFFSET}, \texttt{FETCH}, windows, set-returning functions, or nested \texttt{WITH}); and a single outer expression of the form non-\texttt{DISTINCT} global \texttt{SUM($c$)} or \texttt{COALESCE(SUM($c$), 0)}. Queries using outer, cross, natural, or lateral joins, multi-reference CTEs, computed inner projections, inner aggregates (except the standalone right-hand lookup form defined above, which must project all grouping columns; partial-key \texttt{GROUP BY} lookups return \texttt{OUT}) or windows, or multiple/non-\texttt{SUM} outer expressions fall outside $\mathcal{L}_{\text{src}}$ (\texttt{OUT}); unbound/ambiguous identifiers, non-\texttt{public} schemas, positional aliases over \texttt{*} or base tables, unresolved/lossy join-key types, or exceeded join/source/AST caps ($\text{max\_joins}{=}32$, $\text{max\_sources}{=}64$, $\text{max\_ast}{=}4{,}000$) fail closed as \texttt{UNKNOWN} (exceeding $\text{max\_keys}{=}32$ conservatively drops whole candidate superkeys, never attributes inside a key).

Each base-table occurrence $s$ carries a unique syntactic instance ID (\texttt{block\_path/table\#idx}). For every bag-valued subexpression $R \in \mathcal{L}_{\text{src}}$ below the final outer aggregate, analyzer \texttt{M} maintains: (1)~immutable output slot bindings $\text{Slots}(R)$ mapping each slot ID to its base provenance $(s, \text{table}, \text{col})$ (or $s=\emptyset$ for key-only lookups); (2)~an inclusion-minimal antichain $K_R$ of slot-ID bitmasks representing superkeys; and (3)~for each measure-bearing source instance $s \in \text{Src}(R)$, a multiplicity obligation $M_R(s) \in \{\texttt{ONE}, \texttt{MAY\_REPEAT}\}$ and an earliest proof-loss pointer $W_R(s)$ (\texttt{first\_loss}). Under the combined \texttt{F}+\texttt{M} gate, prior rejections from frozen \texttt{F} are never flipped; when \texttt{M} returns \texttt{OUT}, \texttt{F}'s verdict is retained with no added guarantee; when \texttt{M} returns \texttt{UNPROVEN} (resp.\ \texttt{UNKNOWN}), the gate fails closed with \texttt{BLOCK\_DRIFT} (resp.\ \texttt{CLARIFY\_ABSTAIN}).
\end{definition}

\begin{lemma}[Per-Source Multiplicity Preservation in $\mathcal{L}_{\text{src}}$]
\label{lem:persource}
Let $R$ be the bag-valued input to the final global aggregate, or an intermediate bag-valued subexpression below it, in a query of $\mathcal{L}_{\text{src}}$ evaluated under SQL bag semantics over any legal database instance $D \models \mathcal{K}_{\text{uniq}}$ with resolved catalog relations and key-preserving (non-lossy) equi-join equality. Let $\mu_R(D, s, t)$ count output row occurrences in $\text{Bag}(R(D))$ before aggregation (never scalar \texttt{SUM} result rows; the final \texttt{SUM} consumes the certificate rather than defining it) to which base row $t \in s(D)$ contributes. Then:
\begin{enumerate}
    \item \emph{Superkey Soundness:} Every $k \in K_R$ is a strict superkey of $\text{Bag}(R(D))$.
    \item \emph{Per-Source At-Most-Once Contribution:} For every $s \in \text{Src}(R)$,
    {\small\[
    M_R(s) = \texttt{ONE} \;\implies\; \forall D \models \mathcal{K}_{\text{uniq}},\; \forall t \in s(D),\; \mu_R(D, s, t) \le 1.
    \]}
\end{enumerate}
\end{lemma}
\begin{proof}
We proceed by structural induction over the five operators of $\mathcal{L}_{\text{src}}$.
\emph{(1)~Base scan $R = T$ (occurrence $s$):} Every catalog key $k \in \mathcal{K}_{\text{uniq}}(T)$ holds on $D(T)$ and antichain minimization retains only valid keys; every row $t \in T(D)$ appears once, so $\mu_T(D, s, t) = 1$ and $M_T(s) = \texttt{ONE}$.
\emph{(2)~Positive selection $R = \sigma_P(A)$:} Selection only deletes row occurrences, preserving every superkey $k \in K_A$; whenever $M_A(s) = \texttt{ONE}$, induction gives $\mu_R(D, s, t) \le \mu_A(D, s, t) \le 1$.
\emph{(3)~Plain bag projection $R = \pi_{\vec{e}}(A)$ (with optional positional renaming):} SQL bag projection induces a $1$-to-$1$ bijection between output row occurrences of $A(D)$ and $R(D)$, and positional CTE/subquery column lists rename slots strictly by position while keeping slot IDs and key bitmasks intact. Retaining only keys $k \in K_A$ whose every slot ID is plainly projected preserves~(1). Crucially, even when all catalog key columns of $s$ are dropped from $\vec{e}$, the row bijection leaves $\mu_R(D, s, t) = \mu_A(D, s, t)$ unchanged, so $M_R(s) = M_A(s)$ preserves~(2).
\emph{(4)~Standalone right-side key-only lookup ($R = \delta_{\vec{k}}(\sigma_P(T))$ or non-\texttt{ROLLUP} scalar-aggregate $\gamma_{\vec{k},\vec{a}}(\sigma_P(T))$):} With set-returning functions excluded, SQL \texttt{DISTINCT} (including repair operator \texttt{D}'s right-side deduplication) and non-\texttt{ROLLUP} \texttt{GROUP BY} emit at most one row per distinct tuple of values on $\vec{k}$ (including at most one \texttt{NULL} group), so $K_R = \{\vec{k}\}$ satisfies~(1); $\text{Src}(R) = \emptyset$ satisfies~(2) vacuously, and any outer \texttt{SUM} referencing $R$ is rejected as \texttt{OUT}.
\emph{(5)~\texttt{INNER} equi-join $R = A \bowtie_\theta B$:} Extract unmodified cross-side column equalities strictly from top-level positive conjuncts (\texttt{AND}/\texttt{Paren}, never descending into \texttt{OR}/\texttt{NOT}, rejecting self-equalities \texttt{a.x=a.x}) and \texttt{USING}, yielding matched slot masks $S_A, S_B$. Because SQL \texttt{INNER JOIN} rejects \texttt{NULL} equality and join equality is key-preserving on matched domains, if $\text{unique}_B \equiv \exists k \in K_B: k \subseteq S_B$, then by induction~(1) every row occurrence of $A(D)$ matches at most one row occurrence of $B(D)$, preserving $K_A$ in $K_R$ and preserving $\mu_R(D, s, t) \le \mu_A(D, s, t) \le 1$ for every $s \in \text{Src}(A)$ with $M_A(s) = \texttt{ONE}$. Symmetrically, $\text{unique}_A \equiv \exists k \in K_A: k \subseteq S_A$ preserves $K_B$ and $M_B(s) = \texttt{ONE}$. Whenever $\neg\text{unique}_B$ (resp.\ $\neg\text{unique}_A$), every source in $A$ (resp.\ $B$) monotonically transitions to $\texttt{MAY\_REPEAT}$ and records this join path as $W_R(s)$ if unset. Product keys $\{k_A \cup k_B\}$ uniquely identify pairs in $\text{Bag}(A(D)) \times \text{Bag}(B(D))$; antichain pruning or conservative dropping under $\text{max\_keys}$ only removes superkeys and thus preserves~(1).
\emph{Corollary:} If an outer global non-\texttt{DISTINCT} \texttt{SUM($c$)} (or \texttt{COALESCE(SUM($c$), 0)}) binds uniquely to a source $s \in \text{Src}(R)$ matching $e_{\text{tbl}}$ with $M_R(s) = \texttt{ONE}$, then each row of $s$ contributes to the sum at most once.
\end{proof}

Building on prior work on relational keys, summarizability, and provenance~\cite{yan1994_eager,chaudhuri1994_groupby_join,lenz1997_summarizability,cheney2009_provenance}, we decouple projected keys $K_R$ from static per-source bag multiplicity $M_R(s)$ over untrusted multi-table CTE chains, paired with \texttt{first\_loss} localization. Per \texttt{INNER} join step (\texttt{max\_keys}~$=k$, mask width $b$ words, $s$ sources, $|E|$ equalities across $a$ aliases), equality resolution runs in $O(|E|\cdot a)$, per-source updates in $O(s)$, candidate masks $c \le 2k+k^2$ (pairwise unions formed only when $K_{\text{new}}=\emptyset$ or $|K_A||K_B|\le k$), and antichain sorting/dominance pruning in $O(c\log c\cdot b + c^2 b)$ before truncating only whole keys to $k$ (conditional join-step bound; sweeping $k \in \{1,4,8,32\}$ on Matrix-72 $+$ Held-out-15 yields identical $31/31$ safe, $0/56$ FA, and $0$ pruned keys at $6.06$--$7.26$\,ms/query). For example, on the separately evaluated Cohort~V failure \texttt{c5\_f1\_pts\_14} (archived SQL, original \texttt{bird\_formula1} DDL, manual contract; excluded from the $1{,}113$-candidate pool), \texttt{M} localizes proof loss on \texttt{SUM(points)} (\texttt{cte\_results\_2013/\allowbreak results\#0}) to \texttt{cte\_qualified\_results/\allowbreak join\_2}, where right alias \texttt{p} (\texttt{pitstops}) matches only \texttt{[driverid, raceid]} instead of its composite key \texttt{[driverid, raceid, stop]}.

\subsection{Standalone Verification: \textsc{ContractSemantics-112}}
\label{sec:cs96}

\begin{table*}[t]
\centering
\caption{Head-to-head audit on \textsc{ContractSemantics-112} ($104$ in-scope cases across C1--C5 and C7--C9 + $8$ out-of-scope C6 boundary probes), comparing the unhardened outer-block checker (\textsc{Outer-Only}) against \textsc{IntentGuard} (with $1{,}000$-query latency benchmark).}
\label{tab:contract_sem96}
\footnotesize
\resizebox{\textwidth}{!}{%
\begin{tabular}{@{}lrcrrrl@{}}
\toprule
\textbf{Category} & \textbf{$N$} & \textbf{\textsc{Outer-Only} (FA/FR)} & \textbf{\textsc{IG} Exact} & \textbf{\textsc{IG} FA} & \textbf{\textsc{IG} FR} & \textbf{Key Property / Boundary} \\
\midrule
\IGCsTableRows
\bottomrule
\end{tabular}}
\end{table*}

Table~\ref{tab:contract_sem96} compares \textsc{Outer-Only} vs.\ \textsc{IntentGuard} on \textsc{Contract\-Semantics-112}: $40$ core cases (C1--C5), $36$ adversarial bypasses (C7: CTE fanout \texttt{c4\_aw\_14}, \texttt{LEFT JOIN ON} leakage, \texttt{GROUP BY} collapse, \texttt{ROLLUP}/\allowbreak\texttt{CUBE}, self-equalities, \texttt{SUM(1)}, substring \texttt{5}/\texttt{50}, sub-day shifts, \texttt{NOT}/\allowbreak\texttt{OR}/\allowbreak\texttt{UNION ALL}), $12$ valid idioms (C8: ordinal/alias \texttt{GROUP BY}, mixed \texttt{TIMESTAMP(0)}/\allowbreak\texttt{TIMESTAMP(6)}, \texttt{DATE\_TRUNC}), $16$ independent red-team cases (C9: child-key CTE grouping, uncorrelated \texttt{EXISTS}, peer-lookup spoofing, \texttt{FILTER}/\allowbreak\texttt{OFFSET}/\allowbreak\texttt{FETCH}/\allowbreak\texttt{DISTINCT ON}/\allowbreak\texttt{EXCEPT}), and $8$ out-of-scope C6 probes. \textsc{IntentGuard} raises expected screening decisions (including required out-of-fragment rejections) from $55/104$ ($39$ FA, $10$ FR) to \textbf{$104/104$ ($0$ FA, $0$ FR)} at \textbf{$\IGLatPfi$\,ms P50 / $\IGLatPnn$\,ms P99} ($1{,}000$ checks; $\IGReplayPfi$/$\IGReplayPnn$\,ms across $\IGReplayN$ Cohort~VII multi-CTE queries), while admitting $7/8$ C6 semantic-limit probes (Remark~\ref{prop:boundary}).

\subsection{Database Execution Substrate}
\label{sec:substrate}
\textsc{IntentGuard} sits above four standard database governance controls: (1)~gateway-prepended wire comments (\texttt{/* source=\allowbreak ai\_agent ... */}); (2)~read-only session enforcement (\texttt{SET default\_\allowbreak transaction\_\allowbreak read\_\allowbreak only = on}), concurrency cap $\text{Cap}=2$, and timeout precedence $T_{\text{cli}} \ge T_{\text{srv}} + \Delta_{\text{net}}$~\cite{nygard2018_releaseit,dean2013_tail}; (3)~per-call HTTP timeout budgeting $W_{\max} - t_{\text{elapsed}}$; and (4)~optional pre-flight \texttt{EXPLAIN} cost gating and a $0.5\,T_{\text{srv}}$ repeat-timeout watchdog (\S\ref{sec:sys_attr}).

\section{Experimental Evaluation}
\label{sec:eval}

\subsection{Workloads, Unified Protocol, and Reproducibility}
All prospective experiments (Cohorts~IV--VIII) run inside air-gapped $2$-vCPU Docker PostgreSQL~16 containers (\texttt{--network none}, read-only role, $\text{Cap}=2$, \texttt{temperature=\allowbreak 0.0}) under the frozen \textsc{IntentGuard} verifier \texttt{F} (and opt-in \texttt{F}+\texttt{M}/\texttt{Hybrid-IG} in Cohorts~VII--VIII), using measured wall clocks for Call~1, Call~2, Call~3, \texttt{EXPLAIN}, AST verification/repair, and PG16 execution. Historical ablation cohorts (Cohorts~I--III) retain their original early checker implementations without retroactive re-stamping. Table~\ref{tab:cohorts_overview} summarizes exact verified PG16 row counts across all eight cohorts. Every recovery task starts from a PostgreSQL \texttt{SQLSTATE 57014} cancellation at $T_{\text{srv}}$: \texttt{Nat.} counts unmodified Turn-1 drafts hitting \texttt{57014} naturally, whereas \texttt{Seed} counts tasks where a slow-plan pattern is seeded into $s_0$. Offline counterfactual grading evaluates every delivered query sequentially on $D_0$ (base), $D_1$ (microsecond \texttt{23:59:59.500000} boundary rows; omitted on zero-timestamp Cohorts~V and VIII, which grade on $D_0, D_2, D_3$), $D_2$ (filter shock), and $D_3$ (equal-sum $1{:}N$ multiplicity shock exposing \texttt{SUM(DISTINCT)})~\cite{zhong2020_testsuite}. We report both \emph{strict raw} exact \texttt{Decimal} match and empty-slice scalar \texttt{SUM} \texttt{NULL}/\texttt{0} normalized match side-by-side in Table~\ref{tab:p12_c4_clean} (and verify \texttt{raw=norm} on $144/144$ runs in Table~\ref{tab:date_strong_baseline} and $118/120$ vs.\ $120/120$ in Table~\ref{tab:cohort8_online_fm}). Alongside exact and silent-wrong rates, we report $\text{Utility}@X = (n_{\text{exact}} - X \cdot n_{\text{wrong}})/N$~\cite{alrashed2026_pvldb_verif}, Wilson $95\%$ CIs, exact two-sided McNemar tests~\cite{mcnemar1947_note}, and task-clustered paired bootstrap CIs ($10{,}000$ resamples) whenever models share tasks.

\begin{table}[t]
\centering
\caption{Verified PostgreSQL~16 evaluation cohorts (prospective Cohorts~IV--VIII use frozen \texttt{F} and opt-in \texttt{F}+\texttt{M}/\texttt{Hybrid-IG}; historical Cohorts~I--III full tables archived in public artifact).}
\label{tab:cohorts_overview}
\footnotesize
\resizebox{\columnwidth}{!}{%
\begin{tabular}{@{}llrrll@{}}
\toprule
\textbf{Cohort} & \textbf{Public Warehouses} & \textbf{PG16 Rows} & \textbf{Tasks} & \textbf{Verifier} & \textbf{Regime ($T_{\text{srv}}$)} \\
\midrule
Cohort IV & NYC, WWE, AdvWorks & $1{,}688{,}269$ & $59$ ($42$ mini) & Frozen \texttt{F} & Natural Turn-1 TO ($420$\,ms) \\
Cohort V & BIRD-Dev \texttt{fin}, \texttt{f1}* & $1{,}525{,}611$ & $30{\times}2$ mod. & Frozen \texttt{F} & Zero-\texttt{TIMESTAMP} ($350$\,ms) \\
Cohort VI & Olist E-Com, Banking & $425{,}069$ & $30 + 6$ amb. & Frozen \texttt{F} & Held-out blind ($500$\,ms) \\
Cohort VII & Olist, Banking, BIRD \texttt{fin}* & $986{,}722$ & $48{\times}2$ / ${\times}3^\ddagger$ & \texttt{F} / \texttt{Hybrid-IG} & Shared-$\mathcal{I}_q$ ($1{,}000$\,ms) \\
\textbf{Cohort VIII} & BIRD \texttt{f1}/\texttt{fin}, Olist, AdvW* & $2{,}229{,}636$ & $60{\times}2$ fam. & \textbf{Online \texttt{F}+\texttt{M}} & Zero-TS Multi-CTE ($800$\,ms) \\
\midrule
Cohorts I--III & 9 public warehouses (hist.) & $7{,}982{,}727$ & $248 + 48$ amb. & Early (hist.) & Zero-shot / syntax-wrap (\S\ref{sec:sys_attr}) \\
\bottomrule
\multicolumn{6}{@{}l@{}}{\scriptsize *Cohorts~V and VIII use PG16 projections of public BIRD-Dev and Spider~2.0-Lite tables ($D_0,D_2,D_3$). $^\ddagger$Frozen Cohort~VII runs $2$ OpenAI models ($96$ slots); contemporaneous \texttt{Hybrid-IG} trial adds \texttt{Qwen3-80B} ($144$ slots).}
\end{tabular}}
\end{table}

\subsection{Natural Timeout Recovery \& Causal Mechanism Isolation (Cohort~IV)}
\label{sec:eval_c4}
Cohort~IV loads $1{,}688{,}269$ rows across \textsc{NYC Urban} ($871{,}286$), \textsc{WWE} ($585{,}035$), and \textsc{AdventureWorks} ($231{,}948$), with $179$ microsecond \texttt{23:59:59.500000} shocks in $D_1$. Starting from the exact Turn-1 timed-out queries ($N=59$ \texttt{gpt-4.1} and $N=42$ \texttt{4.1-mini}, $T_{\text{srv}}=420$\,ms, $\le 3$ calls, $\le 15.0$\,s), Table~\ref{tab:p12_c4_clean} compares seven configurations run sequentially to avoid container CPU contention. To isolate gating from prompting, \texttt{M4p}, \texttt{M4a}, \texttt{M3b}, and \texttt{M4} share the \emph{exact same} measured Call-1 contract $\mathcal{I}_q$ (formatted neutrally as ``\texttt{d1 through d2 (inclusive)}'' with no \texttt{< next\_day} syntax hints) and the \emph{exact same} Call-2 candidate $\text{cand}_1$.

\begin{table*}[t]
\centering
\caption{Sequential shared-prefix Cohort~IV evaluation ($T_{\text{srv}}=420$\,ms, $\le 3$ LLM calls, real $15.0$\,s clock, $D_0$--$D_3$ with \texttt{.500000} shocks). Both \textbf{Strict Raw} and \textbf{Norm.\ Exact} (empty-slice \texttt{SUM} \texttt{NULL}/\texttt{0} normalization; all gaps are $13$ flagship / $12$ mini \textsc{WWE} empty-\texttt{SUM} slices on $D_2$/$D_3$) close independently ($\text{Exact}+\text{SW}+\text{Undel.}=N$). \textbf{Norm.\ 95\% CI} refers to \textbf{Norm.\ Exact}.}
\label{tab:p12_c4_clean}
\footnotesize
\resizebox{\textwidth}{!}{%
\begin{tabular}{@{}llrrrrrrrrrl@{}}
\toprule
\textbf{Model ($N$)} & \textbf{Recovery Configuration} & \textbf{Raw Ex.\ (SW)} & \textbf{Norm.\ Ex.\ (SW)} & \textbf{Norm.\ 95\% CI} & \textbf{Abst./T.O.} & \textbf{Blk (Snap)} & \textbf{Calls} & \textbf{P50/P95 (s)} & \textbf{Non-NYC} & \textbf{\texttt{M4} vs.\ Row ($p$)} \\
\midrule
\texttt{gpt-4.1} (59) & \texttt{M2}: PlanOnly (\texttt{EXPLAIN}) & 24 (35) & 24 (35) [40.7\%] & [29.1, 53.4] & 0 / 0 & 0 (0) & 1.00 & 3.85 / 6.88 & 24/39 & $35\text{W}/0\text{L}$ ($5.8{\times}10^{-11}$) \\
 & \texttt{M3}: \textsc{SQLens}~\cite{gong2025_sqlens} & 25 (34) & 25 (34) [42.4\%] & [30.6, 55.1] & 0 / 0 & 0 (0) & 2.03 & 6.21 / 12.29 & 25/39 & $34\text{W}/0\text{L}$ ($1.2{\times}10^{-10}$) \\
 & \texttt{S0}: Static Rule Only ($0$ $\mathcal{I}_q$) & 44 (15) & 57 (2) [96.6\%] & [88.5, 99.1] & 0 / 0 & 39 (6) & 1.66 & 5.29 / 12.31 & 37/39 & $2\text{W}/0\text{L}$ ($0.500$) \\
 & \texttt{M4p}: PromptOnly (Shared $\mathcal{I}_q$) & 25 (34) & 25 (34) [42.4\%] & [30.6, 55.1] & 0 / 0 & 0 (0) & 2.00 & 5.82 / 11.87 & 25/39 & $34\text{W}/0\text{L}$ ($1.2{\times}10^{-10}$) \\
 & \texttt{M4a}: Temporal-Only Gate & 45 (13) & 58 (0) [98.3\%] & [91.0, 99.7] & 0 / 1 & 40 (6) & 2.68 & 8.26 / 14.45 & 38/39 & $1\text{W}/0\text{L}$ ($1.000$) \\
 & \texttt{M3b}: Shared $\mathcal{I}_q$ + LLM Critic & 24 (32) & 24 (32) [40.7\%] & [29.1, 53.4] & 2 / 1 & 2 (0) & 3.00 & 8.47 / 13.74 & 24/39 & $35\text{W}/0\text{L}$ ($5.8{\times}10^{-11}$) \\
 & \textbf{\texttt{M4}: Full \textsc{IntentGuard} (\texttt{F})} & \textbf{46 (13)} & \textbf{59 (0) [100.0\%]} & [93.9, 100.0] & 0 / 0 & 40 (6) & 2.68 & 8.16 / 12.76 & \textbf{39/39} & \textbf{Reference} \\
\midrule
\texttt{4.1-mini} (42) & \texttt{M2}: PlanOnly (\texttt{EXPLAIN}) & 7 (35) & 7 (35) [16.7\%] & [8.3, 30.6] & 0 / 0 & 0 (0) & 1.00 & 3.69 / 7.15 & 7/22 & $31\text{W}/0\text{L}$ ($9.3{\times}10^{-10}$) \\
 & \texttt{M3}: \textsc{SQLens}~\cite{gong2025_sqlens} & 8 (34) & 8 (34) [19.0\%] & [10.0, 33.3] & 0 / 0 & 0 (0) & 2.00 & 6.53 / 10.40 & 8/22 & $30\text{W}/0\text{L}$ ($1.9{\times}10^{-9}$) \\
 & \texttt{S0}: Static Rule Only ($0$ $\mathcal{I}_q$) & 20 (22) & 32 (10) [76.2\%] & [61.5, 86.5] & 0 / 0 & 28 (2) & 1.67 & 6.22 / 10.22 & 14/22 & $9\text{W}/3\text{L}$ ($0.146$) \\
 & \texttt{M4p}: PromptOnly (Shared $\mathcal{I}_q$) & 11 (31) & 11 (31) [26.2\%] & [15.3, 41.1] & 0 / 0 & 0 (0) & 2.00 & 5.99 / 9.23 & 11/22 & $27\text{W}/0\text{L}$ ($1.5{\times}10^{-8}$) \\
 & \texttt{M4a}: Temporal-Only Gate & 27 (15) & 39 (3) [92.9\%] & [81.0, 97.5] & 0 / 0 & 31 (2) & 2.74 & 9.00 / 12.85 & 19/22 & $3\text{W}/4\text{L}$ ($1.000$) \\
 & \texttt{M3b}: Shared $\mathcal{I}_q$ + LLM Critic & 11 (26) & 11 (26) [26.2\%] & [15.3, 41.1] & 5 / 0 & 5 (0) & 3.00 & 8.44 / 13.15 & 11/22 & $27\text{W}/0\text{L}$ ($1.5{\times}10^{-8}$) \\
 & \textbf{\texttt{M4}: Full \textsc{IntentGuard} (\texttt{F})} & \textbf{26 (12)} & \textbf{38 (0) [90.5\%]} & [77.9, 96.2] & 3 / 1 & 33 (2) & 2.79 & 9.53 / 13.96 & \textbf{19/22} & \textbf{Reference} \\
\bottomrule
\end{tabular}}
\end{table*}

\paragraph{Symbolic Gating vs.\ Prompting, Critics, and Static Rules.}
Under neutral contracts without syntax hints, \texttt{M4p} solves $25/59$ ($34$ SW) on \texttt{gpt-4.1} and $11/42$ ($31$ SW) on \texttt{4.1-mini}, routinely inheriting $s_0$'s \texttt{<= 'YYYY-MM-DD'} bug (e.g., \texttt{c4\_wwe\_01}). A third-call LLM critic (\texttt{M3b}) blocked the first candidate in $2$ of $59$ runs on \texttt{gpt-4.1} and $5$ of $42$ on \texttt{4.1-mini}, leaving $32$ and $26$ SW at $3.00$ calls ($13.74$\,s P95 on \texttt{gpt-4.1}). Replacing it with $\IGLatPfi$\,ms \textsc{IntentGuard} (\texttt{M4}) raises normalized accuracy to \textbf{$59/59$ ($46/59$ strict raw, $0$ norm.\ SW, $p{=}1.2{\times}10^{-10}$ vs.\ \texttt{M4p})} on \texttt{gpt-4.1} and \textbf{$38/42$ ($26/42$ strict raw, $0$ norm.\ SW, $p{=}1.5{\times}10^{-8}$)} on \texttt{4.1-mini} (lower \texttt{gpt-4.1} P95: $12.76$\,s vs.\ $13.74$\,s). On \texttt{gpt-4.1}, static lint \texttt{S0} reaches $57/59$ ($44$ raw, $2$ SW) and temporal-only \texttt{M4a} reaches $58/59$ ($45$ raw, $1$ TO); on \texttt{4.1-mini}, \texttt{S0} drops to $32/42$ ($10$ SW) and \texttt{M4a} leaves $3$ non-temporal SW ($39/42$, incl.\ \texttt{c4\_aw\_04}/\texttt{14}), whereas full \texttt{M4} trades $1$ exact recovery for $3$ fewer SW ($3\text{W}/4\text{L}$: $35$ both-exact, $3$ \texttt{SW}$\to$\texttt{exact}, $3$ \texttt{exact}$\to$\texttt{abstain}, $1$ \texttt{exact}$\to$\texttt{deadline}; $\Delta\text{Utility}@X=(3X{-}1)/42$, favoring \texttt{M4} for $X>1/3$; $2/3$ wins are Call-2 fanout catches, remaining $1\text{W}/4\text{L}$ reflect Call-3 retry/timing variance). The $6$ (\texttt{gpt-4.1}) and $2$ (\texttt{4.1-mini}) \texttt{Snap} entries (snapshot-passing structural blocks, distinct from safe-query rejections \texttt{SafeRej} in Tables~\ref{tab:cohort8_online_fm}--\ref{tab:persource_eval}) were \texttt{<= 'YYYY-MM-DD'} violations on \texttt{TIMESTAMP(6)} columns repaired with $0$ regressions. Strict raw tuple equality shifts all non-\texttt{M4p} arms identically by $13$ (\texttt{gpt-4.1}) / $12$ (\texttt{4.1-mini}) \textsc{WWE} empty-slice \texttt{SUM} \texttt{NULL}/\texttt{0} rows (\texttt{M4} vs.\ \texttt{M4p}: $21\text{W}/0\text{L}$ raw, $p{=}9.5{\times}10^{-7}$; $15\text{W}/0\text{L}$ raw, $p{=}6.1{\times}10^{-5}$).

\subsection{Zero-\texttt{TIMESTAMP} \textsc{BIRD-Dev} Schema Boundary (Cohort~V)}
\label{sec:eval_c5}
To test join-multiplicity recovery on schemas with zero \texttt{TIMESTAMP} columns and no synthetic columns, Cohort~V loads PostgreSQL~16 projections of the \textsc{BIRD-Dev}~\cite{li2023_bird} \texttt{financial} ($1{,}073{,}419$ rows) and \texttt{formula\_1} ($452{,}192$ rows; $1{,}525{,}611$ total) tables (selecting columns, trimming strings, and renaming SQL keywords \texttt{order}$\to$\texttt{pay\_order} and \texttt{date}$\to$\texttt{acc\_date}) at $T_{\text{srv}}=350$\,ms, paired with $30$ constructed multi-table parent-loan, sibling order-transaction, and \texttt{results}--\texttt{laptimes}--\texttt{pitstops} queries and reference SQLs ($\times 2$ models $= 60$ runs, graded locally across three counterfactual instances $D_0, D_2, D_3$; this is a BIRD-derived schema workload rather than an official BIRD leaderboard score).

\begin{table}[t]
\centering
\caption{Cohort~V zero-\texttt{TIMESTAMP} workload on PostgreSQL projections of \textsc{BIRD-Dev} tables ($1{,}525{,}611$ PG16 rows, $30$ constructed join-multiplicity queries, $T_{\text{srv}}=350$\,ms, $D_0,D_2,D_3$). \texttt{Nat.\,TO}: natural Turn-1 timeouts; \texttt{SW}: silent wrong; \texttt{Snap}: snapshot-passing structural blocks.}
\label{tab:p12_c5_bird}
\footnotesize
\resizebox{\columnwidth}{!}{%
\begin{tabular}{@{}lrrrrl@{}}
\toprule
\textbf{Model ($N$, Nat.\,TO)} & \textbf{\texttt{M2} PlanOnly} & \textbf{\texttt{M4p} PromptOnly} & \textbf{\texttt{M4} \textsc{IntentGuard}} & \textbf{Blk (Snap)} & \textbf{\texttt{M4} vs.\ \texttt{M4p}} \\
\midrule
\IGCfiveCleanRows
\bottomrule
\end{tabular}}
\end{table}

Table~\ref{tab:p12_c5_bird} defines the parity boundary: \textsc{IntentGuard} matches \texttt{M4p} ($32/60 = 53.3\%$, $0\text{W}/0\text{L}$, $p=1.000$) and essentially ties \texttt{M2} ($33/60$, $0\text{W}/1\text{L}$, $p=1.000$) with \textbf{$0/60$ false blocks}. Pre-execution screening blocks $4$ candidates before touching PostgreSQL ($3$ \texttt{SUM(DISTINCT)} fanout rewrites on \texttt{4.1-mini} and $1$ ambiguous-intent contract block on \texttt{gpt-4.1}), while missing $1$ two-hop multi-table CTE fanout (\texttt{c5\_f1\_pts\_14} on \texttt{4.1-mini}, Remark~\ref{prop:boundary}(iv)); on the $1.06\text{M}$-row \texttt{trans} table at $T_{\text{srv}}=350$\,ms, both \texttt{M2} and \texttt{M4} are limited mainly by physical scan timeouts on unindexed \texttt{loan}--\texttt{trans} joins ($26/60$ timeouts) rather than semantic drift.

\subsection{Held-Out Warehouses \& Consistent-Timeout Isolation (Cohorts~VI \& VII)}
\label{sec:eval_c6}

\paragraph{Held-Out Six-Family Blind Evaluation (Cohort~VI, Table~\ref{tab:p12_cohort6}).}
Cohort~VI loads \textsc{Olist} ($415{,}201$ rows) and \textsc{Banking} ($9{,}868$ rows; $425{,}069$ total) across $30$ valid queries spanning five structural families (\texttt{F1}: \textsc{Olist} timestamp and peer-price count; \texttt{F2}: \textsc{Olist} zero-timestamp sibling sum; \texttt{F3}: \textsc{Banking} zero-timestamp transaction sum; \texttt{F4}: \textsc{Banking} timestamp customer count; \texttt{F5}: clean single-grain $N{:}1$ join with peer average) plus $6$ ambiguous prompts (\texttt{F6}) at $T_{\text{srv}}=500$\,ms (\texttt{gpt-4.1}), running all five arms from identical $s_0$ (with \texttt{M4p} and \texttt{M4} sharing neutral $\mathcal{I}_q$ and $\text{cand}_1$).

\begin{table}[t]
\centering
\caption{Held-out Cohort~VI evaluation on \textsc{Olist} and \textsc{Banking} ($N=30$ valid $= 6$ \texttt{Nat.} $+ 24$ \texttt{Seed}, with $6$ clean $N{:}1$ \texttt{F5} tasks, plus $6$ ambiguous \texttt{F6}; $T_{\text{srv}}=500$\,ms, \texttt{gpt-4.1}; all P50 values use standard even-$N$ medians, unified with Table~\ref{tab:sota_compare}).}
\label{tab:p12_cohort6}
\footnotesize
\resizebox{\columnwidth}{!}{%
\begin{tabular}{@{}lrrrrrrrl@{}}
\toprule
\textbf{Method} & \textbf{Valid ($30$)} & \textbf{Nat.} & \textbf{Seed} & \textbf{\texttt{F5}} & \textbf{Silent Err} & \textbf{Amb.\,Fab.} & \textbf{P50} & \textbf{\texttt{M4} vs.\ Row} \\
\midrule
\texttt{M2}: Plan+Index Only & 21/30 (70.0\%) & 6/6 & 15/24 & 6/6 & 9/30 (30.0\%) & 6/6 & 3.89\,s & $9\text{W}/1\text{L}$ ($p=0.021$) \\
\texttt{M3}: \textsc{SQLens}~\cite{gong2025_sqlens} & 21/30 (70.0\%) & 6/6 & 15/24 & 6/6 & 9/30 (30.0\%) & 6/6 & 6.13\,s & $9\text{W}/1\text{L}$ ($p=0.021$) \\
\texttt{S0}: Static Rule Only & 29/30 (96.7\%) & 6/6 & 23/24 & 6/6 & 1/30 (3.3\%) & 6/6 & 4.05\,s & $1\text{W}/1\text{L}$ ($p=1.000$) \\
\texttt{M4p}: Shared Contract-in-Prompt & 21/30 (70.0\%) & 5/6 & 16/24 & 5/6 & 8/30 (26.7\%) & \textbf{0/6} & 5.49\,s & $8\text{W}/0\text{L}$ ($p=0.0078$) \\
\textbf{\texttt{M4}: \textsc{IntentGuard} (Full)} & \textbf{29/30 (96.7\%)} & 5/6 & 24/24 & 5/6 & \textbf{0/30 (0.0\%)} & \textbf{0/6} & 6.63\,s & \textbf{Ref} \\
\bottomrule
\end{tabular}}
\end{table}

\textsc{IntentGuard} solves \textbf{$29/30$ ($96.7\%$, $0/30$ silent wrong, $0/6$ ambiguous fabrications)}, outperforming symmetric \texttt{M4p} ($21/30$, $8$ silent wrong, $8\text{W}/0\text{L}$, $p=0.0078$), \textsc{SQLens} ($21/30$, $9\text{W}/1\text{L}$, $p=0.021$, which also fabricated $6/6$ ambiguous \texttt{F6} prompts when invoked directly), and \texttt{M2} ($21/30$, $9\text{W}/1\text{L}$, $p=0.021$). Contract-free \texttt{S0} reaches $29/30$ on valid queries ($1$ silent wrong), but fabricates \textbf{$6/6$} ambiguous \texttt{F6} requests (compared with $0/6$ for \texttt{M4}), showing why question-level contracts remain necessary alongside static SQL linting. Budget-matched adaptations of \textsc{Alrashed-RT} and \textsc{Alrashed-SE}~\cite{alrashed2026_pvldb_verif} under identical call/time caps are summarized in Table~\ref{tab:sota_compare}.

\paragraph{Orthogonal Real-Clock Shared-Contract Isolation (Cohort~VII, Table~\ref{tab:p12_cohort7}).}
Cohort~VII loads $986{,}722$ rows across \textsc{Olist}, \textsc{Banking}, and \textsc{BIRD Financial} under one consistent $T_{\text{srv}}=1{,}000$\,ms that cancels all $96/96$ initial $s_0$ queries with \texttt{SQLSTATE 57014} ($37$ \texttt{Nat.} + $59$ \texttt{Seed} slow-plan timeouts). We compare \texttt{PlanOnly} (\texttt{M2}), \texttt{PromptOnly} (\texttt{M4p}), and \texttt{HardGate} (\texttt{M4}, full \textsc{IntentGuard}) across $48 \times 2 = 96$ runs; \texttt{PromptOnly} and \texttt{HardGate} use identical real timed Call~1 (median $1.79$\,s on \texttt{gpt-4.1}, $2.35$\,s on \texttt{4.1-mini}), symmetric \texttt{well\_spec} abstention, identical $(s_0, \mathcal{I}_q, \text{cand}_1)$, and shared Call~3 whenever $\text{cand}_1$ is not blocked.

\begin{table}[t]
\centering
\caption{Real-clock Cohort~VII isolation ($96/96$ verified \texttt{57014} at $T_{\text{srv}}=1{,}000$\,ms on $s_0$ and recovery, $W_{\max}=15.0$\,s, symmetric \texttt{well\_spec}, shared unblocked Call~3). \texttt{Nat}: natural Turn-1 timeouts; \texttt{SW}: silent wrong (\texttt{PO}$\to$\texttt{HG}); \texttt{Snap}: snapshot-passing structural blocks.}
\label{tab:p12_cohort7}
\footnotesize
\resizebox{\columnwidth}{!}{%
\begin{tabular}{@{}lrrrrrr@{}}
\toprule
\textbf{Stratum / Model ($n$)} & \textbf{PlanOnly} & \textbf{PromptOnly} & \textbf{HardGate} & \textbf{$\Delta$Exact} & \textbf{SW:\,PO$\to$HG} & \textbf{Blk (Snap)} \\
\midrule
\IGCsevenCleanRows
\bottomrule
\end{tabular}}
\end{table}

On \texttt{gpt-4.1}, \texttt{HardGate} reaches \textbf{$46/48$ ($95.8\%$, $0$ SW, $0/48$ FB)} vs.\ $41/48$ ($85.4\%$, $6$ SW) for \texttt{PromptOnly} ($5\text{W}/0\text{L}$, $p{=}0.0625$, P50 $5.94$\,s / P95 $9.80$\,s), fixing all $5/5$ \texttt{G1} errors and abstaining on unauthorized \texttt{SUM(DISTINCT)} (\texttt{c7\_g3\_06}). On \texttt{4.1-mini}, \texttt{HardGate} reaches \textbf{$40/48$ ($83.3\%$)} vs.\ $30/48$ ($62.5\%$, $10\text{W}/0\text{L}$, $p{=}0.0020$; SW $11{\to}1$; the sole \texttt{FB} on \texttt{c7\_g1\_07} still delivered exact SQL), with both arms abstaining on $6$ \textsc{Olist} \texttt{G4} and $1$ \texttt{G3} task from Call-1 conservatism (Remark~\ref{prop:boundary}(iii)). Pooled ($96$ runs), gating lifts exact recovery $71{\to}86/96$ (\textbf{$15\text{W}/0\text{L}$}, per-run McNemar $p{=}6.1{\times}10^{-5}$) and cuts SW $17{\to}1/96$ ($16$ cuts, $0$ adds, $1$ both-wrong, $79$ neither, $p{=}3.1{\times}10^{-5}$; per-model exact $2{\times}2$ \texttt{both/HG/PO/neither}: $41/5/0/2$ on \texttt{gpt-4.1}, $30/10/0/8$ on \texttt{4.1-mini}). Task-clustered paired bootstrap over the $48$ tasks ($10{,}000$ resamples, \texttt{seed=20261224}; primary over per-run $p$-values) gives $+15.62$\,pp exact ($95\%$ CI $[+7.29, +25.00]$\,pp) and $+16.67$\,pp SW reduction ($[+8.33, +26.04]$\,pp), improving $11/48$ distinct tasks ($4$ both, $1$ \texttt{4.1}-only, $6$ \texttt{mini}-only). All $15$ exact gains occurred in \texttt{G1} ($n{=}24$: exact $8{\to}23$, SW $16{\to}1$, undel.\ $0{\to}0$); outside \texttt{G1} ($n{=}72$: exact $63{\to}63$, SW $1{\to}0$, undel.\ $8{\to}9$), gating prevented $1$ SW (\texttt{c7\_g3\_06}) via abstention. Of $37$ natural timeouts, $30$ were \texttt{gpt-4.1} and $7$ \texttt{4.1-mini} (all $5$ natural \texttt{G1} on \texttt{gpt-4.1}; $0$ \texttt{mini} \texttt{Nat}$\times$\texttt{G1}); exact rose $33{\to}35/37$ (SW $3{\to}0$, undel.\ $1{\to}2$) on natural and $38{\to}51/59$ (SW $14{\to}1$, undel.\ $7{\to}7$) on seeded timeouts (different model/family mix, not a causal test). Table~\ref{tab:nontemporal_2x2} audits all $218$ pairable Call-2 drafts across Cohorts~IV, VI, VII ($227{-}218{=}9$ valid slots are all Call-1 \texttt{well\_spec=false} exits): temporal-only \texttt{M4a} rejected $95$ and admitted $123$, and full \texttt{F} blocked $3/4$ nonmatching admitted drafts ($2$ fanouts \texttt{c4\_aw\_04}/\texttt{14} via Step~7; $1$ \texttt{SUM(DISTINCT)} \texttt{c7\_g3\_06} via Step~4) and $0/119$ matching drafts ($95{+}3{=}98$ matches \S\ref{sec:eval_repair}'s replay set on task/SQL/contract hashes; the $4$th mismatch \texttt{c7\_g1\_08} was a Call-1 leap-year bug).

\begin{table*}[t]
\centering
\caption{Separate contemporaneous $144$-slot Cohort~VII cross-model evaluation ($48{\times}3$ models across $2$ independent families; fresh shared prefix, randomized arm order, exact \texttt{Decimal} $D_0$--$D_3$, \texttt{raw=norm} on $144/144$, $0$ WDE). \texttt{Hybrid-IG} combines Tier-1 deterministic date repair ($6$ slots, $0$ extra calls) with Tier-2 \texttt{F}+\texttt{M} LLM repair ($2$ slots).}
\label{tab:date_strong_baseline}
\footnotesize
\resizebox{\textwidth}{!}{%
\begin{tabular}{@{}lrrrrrrrrrl@{}}
\toprule
\textbf{Arm} & \textbf{\texttt{gpt-4.1} ($48$)} & \textbf{\texttt{4.1-mini} ($48$)} & \textbf{\texttt{Qwen3-80B} ($48$)$^*$} & \textbf{Pooled ($144$)} & \textbf{SW} & \textbf{Abst.} & \textbf{Calls} & \textbf{P50/P95 (s)} & \textbf{U@10} & \textbf{48-Task Clust.\ $\Delta$vs.\,\texttt{PO}} \\
\midrule
\texttt{PO} (PromptOnly) & 46 (2 SW) & 37 (5 SW) & 13 (1 SW) & 96 (66.7\%) & 8 & 40 & 1.72 & 4.97 / 8.80 & $+0.111$ & Ref \\
\texttt{T-DET} (Det.\ AST) & 47 (1 SW) & 41 (1 SW) & 13 (1 SW) & 101 (70.1\%) & 3 & 40 & \textbf{1.72} & \textbf{4.97 / 8.81} & $+0.493$ & $+3.47$\,pp $[+0.69, +6.25]$ \\
\texttt{T-LLM} (\texttt{M4a}) & 47 (1 SW) & 41 (1 SW) & 13 (1 SW) & 101 (70.1\%) & 3 & 40 & 1.76 & 5.00 / 9.26 & $+0.493$ & $+3.47$\,pp $[+0.69, +6.25]$ \\
\texttt{F} (Frozen Full) & \textbf{48 (0 SW)} & \textbf{41 (1 SW)} & 13 (1 SW) & \textbf{102 (70.8\%)} & \textbf{2} & 40 & 1.78 & 5.14 / 9.28 & \textbf{$+0.569$} & $+4.17$\,pp $[+1.39, +7.64]$ \\
\textbf{\texttt{Hybrid-IG}} & \textbf{48 (0 SW)} & \textbf{41 (1 SW)} & 13 (1 SW) & \textbf{102 (70.8\%)} & \textbf{2} & 40 & \textbf{1.74} & \textbf{5.01 / 8.83} & \textbf{$+0.569$} & \textbf{$+4.17$\,pp $[+1.39, +7.64]$} \\
\bottomrule
\end{tabular}}
\parbox{\textwidth}{\scriptsize $^*$\texttt{Qwen3-Next-80B-A3B-Instruct} abstained at Call~1 on $34/48$ peer-average tasks; on OpenAI ($96$), \texttt{Hybrid-IG} reached $89/96$ ($1$ SW, $1.96$ calls, \texttt{4.1-mini} P95 $9.25$\,s vs.\ $10.08$\,s for \texttt{F}), saving $2.02$--$5.99$\,s on $6$ Tier-1 temporal repairs and fixing \texttt{c7\_g3\_05} via Tier-2. Stratified (\texttt{PO}/\texttt{T-DET}$\to$\texttt{F}/\texttt{Hybrid-IG}): \texttt{Nat} ($43$) $38/38{\to}39/39$ (SW $1{\to}0$); \texttt{Seed} ($101$) $58/63{\to}63/63$ (SW $7/2{\to}2$).}
\end{table*}

\begin{table}[t]
\centering
\caption{Conditional offline same-draft audit of the $123$ archived Call-2 drafts admitted by temporal-only \texttt{M4a} (out of $218$ pairable; $95$ rejected by \texttt{M4a}). Not $3$ online recoveries or a general recall rate.}
\label{tab:nontemporal_2x2}
\footnotesize
\resizebox{\columnwidth}{!}{%
\begin{tabular}{@{}lrrl@{}}
\toprule
\textbf{Frozen Full \texttt{F} on \texttt{M4a}-Admitted ($123$)} & \textbf{Match} & \textbf{Nonmatch} & \textbf{Cases} \\
\midrule
Continue Admit & 119 & 1 & \texttt{c7\_g1\_08} (Call-1 leap-year bug) \\
Additional Block ($95{+}3{=}98$) & 0 & 3 & \texttt{c4\_aw\_04}/\texttt{14} (fanout), \texttt{c7\_g3\_06} (\texttt{DISTINCT}) \\
\bottomrule
\end{tabular}}
\end{table}

\paragraph{Cross-Model \texttt{Hybrid-IG} \& Date-Baseline Trial (Table~\ref{tab:date_strong_baseline}).}
Because frozen Table~\ref{tab:p12_cohort7} omitted online temporal-only arms and non-OpenAI models, we ran a separate contemporaneous $144$-slot Cohort~VII evaluation across three models spanning two independent families (\texttt{gpt-4.1}, \texttt{4.1-mini}, and open-weights \texttt{Qwen3-Next-80B-A3B-Instruct}; fresh shared Call~1/2 prefix, randomized arm order, exact \texttt{Decimal} $D_0$--$D_3$, $T_{\text{srv}}=1{,}000$\,ms, $W_{\max}=15.0$\,s; never backfilled into Table~\ref{tab:p12_cohort7}). We compare \texttt{PO}, \textbf{\texttt{T-DET}} (temporal gate + at most one deterministic AST half-open date edit, $0$ extra LLM calls, failing closed on \texttt{OR}/\texttt{NOT}/timezone/relative dates/ambiguous columns), \textbf{\texttt{T-LLM}} (\texttt{M4a} + Call-3 LLM retry), frozen full \textbf{\texttt{F}}, and unified \textbf{\texttt{Hybrid-IG}} (Tier-1 deterministic AST date repair re-verified by full \texttt{F}+\texttt{M}; Tier-2 \texttt{first\_loss}-guided Call-3 LLM retry on structural/multiplicity or unrewritable violations). Three findings emerge:
(1)~\emph{Cross-day aggregate consistency}: pooled across all $144$ runs, \texttt{Hybrid-IG} and \texttt{F} reached $102/144$ ($2$ SW) vs.\ $101/144$ ($3$ SW) for \texttt{T-DET}/\texttt{T-LLM} and $96/144$ ($8$ SW) for \texttt{PO}; on the $96$ OpenAI slots, two independent runs on Dec~24 and Dec~25 yielded identical aggregate counts (\texttt{PO} $83$, \texttt{T-DET} $88$, \texttt{T-LLM} $88$, \texttt{F} $89$, with $96/96$ per-task agreement for \texttt{T-DET}/\texttt{T-LLM}/\texttt{F} and $94/96$ for \texttt{PO} due to two offsetting \texttt{4.1-mini} \texttt{G1} swaps; Table~\ref{tab:date_strong_baseline} is a separate batch from Table~\ref{tab:p12_cohort7} and is never paired across tables);
(2)~\emph{In-sample accuracy with lower calls and P95}: \texttt{Hybrid-IG} matched \texttt{F}'s exact count ($102/144$; $89/96$ OpenAI; $48/48$ on \texttt{gpt-4.1})---catching and repairing natural-timeout \texttt{c7\_g3\_05} (\texttt{SUM(DISTINCT)}) via Tier-2 where \texttt{T-DET} and \texttt{T-LLM} delivered silent errors ($+0.69$\,pp pooled, $+1.04$\,pp OpenAI, CI $[0.00, +3.12]$\,pp, not claimed statistically significant alone)---while executing all $6$ temporal repairs in Tier-1 ($0$ extra LLM calls), saving $2.02$--$5.99$\,s on those $6$ queries (not every query) and lowering mean calls ($1.74$ vs.\ $1.78$) and P95 ($8.83$\,s vs.\ $9.28$\,s; \texttt{4.1-mini} $9.25$\,s vs.\ $10.08$\,s); and
(3)~\emph{Call-1 compiler bottleneck on \texttt{Qwen3-80B}}: on Cohort~VII's peer-average phrasings, \texttt{Qwen3-80B} abstained at Call~1 (\texttt{well\_spec=false}) on $34/48$ tasks (delivering $13/14$ exact on compiled tasks; $0$ arm divergence), exposing upstream Call-1 conservatism and motivating decoupled Call-1 compilers.

\begin{table}[t]
\centering
\caption{Budget-matched PG16 comparison ($\le 3$ calls, $\le 15.0$\,s delivery cutoff) against \textsc{Alrashed-RT} and \textsc{Alrashed-SE} adaptations~\cite{alrashed2026_pvldb_verif} (Dec~2026, \texttt{gpt-4.1} / \texttt{4.1-mini}, \texttt{temp=0}, \texttt{json\_mode}; standalone Call-1 rewrite without Call-1 contract). Cohort~VI excludes $6$ ambiguous prompts (\texttt{Amb.\,Fab.}: \textsc{IG} $0/6$, \texttt{RT} $1/6$, \texttt{SE} $0/6$).}
\label{tab:sota_compare}
\footnotesize
\resizebox{\columnwidth}{!}{%
\begin{tabular}{@{}llrrrrrr@{}}
\toprule
\textbf{Cohort ($N$)} & \textbf{Method} & \textbf{Exact} & \textbf{SW} & \textbf{Undel.} & \textbf{U@10} & \textbf{P50/P95 (s)} & \textbf{\textsc{IG} vs.\ Row} \\
\midrule
VI ($30$) & \textbf{\textsc{IntentGuard}} & \textbf{29} & \textbf{0} & 1 & \textbf{$+0.967$} & $6.63^* / 11.58$ & Ref \\
VI ($30$) & \textsc{Alrashed-RT} & 22 & 8 & 0 & $-1.933$ & $6.79 / 9.59$ & $8\text{W}/1\text{L}$ ($p{=}.039$) \\
VI ($30$) & \textsc{Alrashed-SE} & 13 & 3 & 14 & $-0.567$ & $9.16 / 13.71$ & $17\text{W}/1\text{L}$ ($p{=}1.4\text{e-}4$) \\
\midrule
VII ($96$) & \textbf{\textsc{IntentGuard}} & \textbf{86} & \textbf{1} & 9 & \textbf{$+0.792$} & $6.31 / 10.95$ & Ref \\
VII ($96$) & \textsc{Alrashed-RT} & 79 & 15 & 2 & $-0.740$ & $6.26 / 11.16$ & $16\text{W}/9\text{L}$; SW $14$ cut \\
VII ($96$) & \textsc{Alrashed-SE} & 34 & 7 & 55 & $-0.375$ & $10.34 / 15.18^\dagger$ & $57\text{W}/5\text{L}$ ($p{=}3.1\text{e-}12$) \\
\bottomrule
\end{tabular}}
\parbox{\columnwidth}{\scriptsize $^*$Same $30$ valid runs and unified even-$N$ median ($6.63$\,s) as Table~\ref{tab:p12_cohort6}. $^\dagger$Client-observed wait, not time to an accepted delivery ($0$ deliveries $>15.0$\,s): in Cohort~VII, $5$ \textsc{SE} and $1$ \textsc{RT} runs exceeded the deadline ($6$ \textsc{SE} across VI+VII). Pooled VII run-level tests are descriptive (models share tasks).}
\end{table}

Table~\ref{tab:sota_compare} compares \textsc{IntentGuard} with budget-matched \textsc{Al\-rashed-RT} and \textsc{SE} adaptations (timing \texttt{EXPLAIN}, LLM calls, PG16 sandbox, and execution). Under zero-utility undelivered, sample $\Delta\text{U}@X$ advantages are $(7{+}8X)/30$ and $(16{+}3X)/30$ (C6) and $(7{+}14X)/96$ and $(52{+}6X)/96$ (C7)---positive for all $X \ge 0$. \textsc{RT}'s silent errors occur exclusively on boundary families (\texttt{F1}/\texttt{F4}/\texttt{G1}; C7 exact $16\text{W}/9\text{L}$ reflects \texttt{4.1-mini} Call-1 \texttt{G4} abstentions, while \textsc{IG} cuts $14/0$ SW, $p=1.2\times 10^{-4}$). Of $126$ \textsc{SE} runs ($118$ executing valid PG16 sandboxes, $0$ DDL setup errors), $69$ returned no answer: $8$ stopped at JSON parsing, $55$ abstained after a toy expected-value mismatch, and $6$ exceeded the deadline.

\begin{table*}[t]
\centering
\caption{Cohort~VIII targeted online zero-timestamp multi-table CTE evaluation: primary \textbf{confirmed-timeout recovery set ($N{=}118$, $59/60$ tasks hitting \texttt{57014} at $800$\,ms; post-hoc mask excluding both runs of non-timeout $32.7$\,ms empty-slice \texttt{c8\_u\_f1\_05} identically across all arms; \texttt{Raw=Norm} on $118/118$, $0$ WDE)}. Full $120$-run stress totals appear in footnote~$^*$. \texttt{C1 SafeRej}: Call-2 safe blocks; \texttt{Safe Undel}: final undelivered after identical Call-3 retries.}
\label{tab:cohort8_online_fm}
\footnotesize
\resizebox{\textwidth}{!}{%
\begin{tabular}{@{}lrrrrrrrrl@{}}
\toprule
\textbf{Arm ($N{=}118$)} & \textbf{Strict Raw (SW)} & \textbf{Abst./TO} & \textbf{\texttt{mini}/\texttt{Qwen} ($59$/$59$)} & \textbf{C1 SafeRej} & \textbf{Safe Undel.} & \textbf{P50/P95 (s)} & \textbf{59-Task Clust.\ $\Delta$ \texttt{F}+\texttt{M(L)} [95\% CI]} \\
\midrule
\texttt{PO} (PromptOnly) & 96 (22) & 0 / 0 & 59 / 37 & 0 & 0 & 4.58 / 7.34 & $+18.64$\,pp $[+12.71, +24.58]$ ($22\text{W}/0\text{L}$) \\
\texttt{F}+\texttt{K} (Proj.\ Key) & 51 (0) & 67 / 0 & 36 / 15 & 60 & 53 & 6.51 / 10.80 & $+56.78$\,pp $[+46.61, +66.95]$ ($67\text{W}/0\text{L}$) \\
\texttt{F}+\texttt{M(G)} (Generic) & 103 (0) & 15 / 0 & 59 / 44 & 0 & 0 & 5.10 / 8.65 & $+12.71$\,pp $[+7.63, +18.64]$ ($15\text{W}/0\text{L}$) \\
\texttt{F} (Frozen Base) & 112 (0) & 6 / 0 & 59 / 53 & 0 & 0 & 5.08 / 8.51 & $+5.08$\,pp $[+1.69, +9.32]$ ($6\text{W}/0\text{L}$) \\
\textbf{\texttt{F}+\texttt{M(L)} (Struct.\ FB)} & \textbf{118 (0)} & \textbf{0 / 0} & \textbf{59 / 59} & \textbf{0} & \textbf{0} & \textbf{5.06 / 8.48} & \textbf{Reference} ($118/118$ \texttt{M}-certified \texttt{PROVED}) \\
\bottomrule
\end{tabular}}
\parbox{\textwidth}{\scriptsize $^*$Full $120$-run structural stress set (including both non-timeout runs of empty-slice \texttt{c8\_u\_f1\_05}, where \texttt{SUM} returns \texttt{NULL} vs.\ \texttt{0}): Raw Ex.\ (SW) / Norm Ex.\ (SW) / Abst.: \texttt{PO} $96(24)/98(22)/0$; \texttt{F}+\texttt{K} $51(1)/52(0)/68$; \texttt{F}+\texttt{M(G)} $103(1)/104(0)/16$; \texttt{F} $112(1)/113(0)/7$; \texttt{F}+\texttt{M(L)} $118(2)/120(0)/0$ ($7\text{W}/0\text{L}$ norm., $6\text{W}/0\text{L}$ raw vs.\ \texttt{F}).}
\end{table*}

\subsection{Failure Taxonomy, Historical Ablations, and Physical Isolation}
\label{sec:sys_attr}
\textbf{Failure Taxonomy.} Across Cohorts~IV ($65$), VI ($8$), and VII ($17$), $86/90$ \texttt{PromptOnly} silent-wrong runs (all $90$ delivered on Call~2 with $0$ Call-3 retries; matched by SQL identity on C4/C7 and directly on delivered Call-2 SQL on C6) carried an inherited temporal violation (\texttt{<= 'YYYY-MM-DD'}, \texttt{BETWEEN}, \texttt{-1s} on \texttt{TIMESTAMP(6)}, or off-by-one \texttt{c4\_aw\_15}); the remaining $4/90$ were $2$ fanouts, $1$ \texttt{SUM(DISTINCT)}, and $1$ Call-1 leap-year bug. Neural critics (\texttt{M3b}, \textsc{SQLens}, \textsc{Al\-rashed-RT}) approve \texttt{<= 'YYYY-MM-DD'} as inclusive. Contract-free \texttt{S0} misses off-by-one bounds (\texttt{c4\_aw\_15}), CTE fanout (\texttt{c4\_aw\_14}), and fabricates $6/6$ ambiguous \texttt{F6} prompts. Residual misses span Remark~\ref{prop:boundary} (Call-1 errors, unmultiplied column swaps, C6 operator swaps, multi-table CTE fanout) and physical scan timeouts on Cohort~V ($26/60$).
\textbf{Historical Ablations \& Physical Isolation (full tables in Artifact).} On early checker versions, zero-shot Cohort~III ($72$ valid) lifted \texttt{gpt-4.1} $42{\to}54/72$ ($p{=}0.0005$; $18$ column swaps) and \texttt{4.1-mini} $40{\to}47/72$ ($p{=}0.0156$) with $0/16$ ambiguous fabrications; on syntax-wrapped Cohorts~I--II, grounded contracts cut closed-allowlist false blocks $41{\to}1$ ($p{=}1.07{\times}10^{-6}$), won $\text{Utility}@X$ for $X>3$ on Cohort~I \texttt{gpt-4.1}, and blocked $16/16$ ambiguous fabrications. In a $2{\times}2$ (\texttt{Pool}$\times$\texttt{Guard}) stress benchmark ($5{,}000$ pooled/$1{,}500$ unpooled OLTP queries per cell + $2$ AI workers), pooling dominated OLTP latency ($\IGPoolOffPfi{\to}\IGPoolOnPfi$\,ms P50, blocking $\IGPoolAiBlk$ invalid AI scans and cutting unpooled P99 $4.1\times$); under an $8$-worker storm, native DBA caps (\texttt{R3}) drove QPS protection ($634.7{\to}3{,}740.3$ PG16; $429.0{\to}1{,}948.3$ MySQL), while \texttt{EXPLAIN} cost gates/watchdogs (\texttt{R5}) cut PG16 AI DB time $28.3\%$ and MySQL P99 $47.5\%$.

\subsection{Per-Source Multiplicity: Online Cohort~VIII, Controlled Feedback Ablation, \& Archived Replay}
\label{sec:eval_persource}

We separate error detection from recovery after detection. Cohort~VIII targets key-dropping projections and multi-table CTEs across four unmodified public warehouses ($2{,}229{,}636$ PG16 rows: \textsc{BIRD Formula-1} [$20$ tasks], \textsc{BIRD Financial} [$20$], \textsc{Olist} [$10$], \textsc{Ad\-ven\-ture\-Works} [$10$]); all $60$ tasks share $60$ distinct seeded slow plans ($s_0$) across both models, of which $59/60$ hit confirmed \texttt{SQLSTATE 57014} at $T_{\text{srv}}{=}800$\,ms ($118/120$ confirmed-timeout runs; the sole sub-$800$\,ms $s_0$ is empty-slice \texttt{c8\_u\_f1\_05} at $32.7$\,ms, also responsible for the $2$ strict-raw \texttt{NULL}/\texttt{0} mismatches below). We therefore use Cohort~VIII to study selectivity and post-detection repair under controlled structural conditions, not to estimate natural fanout prevalence.

\paragraph{Online Multiplicity Evaluation (Cohort~VIII, Table~\ref{tab:cohort8_online_fm}).}
Thirty tasks are natural fanout-hazard queries without anti-duplication hints (\texttt{U\_Fanout}); thirty are safe key-dropping dimension chains (\texttt{S\_Safe\_KeyDrop}). Across $60{\times}2 = 120$ shared-prefix runs (\texttt{4.1-mini} and \texttt{Qwen3-Next-\allowbreak 80B-A3B-Instruct}, randomized order, exact \texttt{Decimal} $D_0,D_2,D_3$), $120/120$ Call-2 drafts entered $\mathcal{L}_{\text{src}}$ by construction (contrast $485/1{,}113$ in archived Table~\ref{tab:persource_eval}). Two effects emerge:
(1)~\emph{Selectivity over \texttt{F}+\texttt{K}}: \texttt{F}+\texttt{K} blocked $60/60$ Call-2 safe drafts across both models; even with identical Call-3 retries on all $60$, $53/60$ safe runs ($68$ total) stayed undelivered vs.\ $0/60$ for \texttt{F}+\texttt{M(L)} ($+56.67$\,pp norm., $68\text{W}/0\text{L}$); and
(2)~\emph{Post-detection repair on \texttt{Qwen3-80B}}: \texttt{4.1-mini} hit a prompting ceiling ($59/59$ confirmed-timeout raw; $60/60$ norm.), whereas \texttt{Qwen3-80B} \texttt{PO} emitted $22/60$ fanout errors ($9$ F1, $5$ AdvWorks, $4$ Financial, $4$ Olist). Frozen \texttt{F} already blocked all $22/22$ and repaired $15/22$ (per-task \texttt{F} vs.\ \texttt{F}+\texttt{M(G)} on $N{=}118$: $10$ \texttt{F}-only vs.\ $1$ \texttt{F}+\texttt{M(G)}-only, reflecting \texttt{F}'s CTE pre-aggregation hint vs.\ generic wording), while \texttt{F}+\texttt{M(L)} repaired $21/22$ raw ($118/118$ confirmed-timeout; $120/120$ norm.\ / $118/120$ raw overall). All $7$ norm.\ net wins over \texttt{F} ($6$ raw) occurred on \texttt{Qwen3-80B} ($6$ F1 \texttt{pitstops}, $1$ Olist \texttt{c8\_u\_ol\_03}; $0$ on Financial/AdvWorks; leave-one-warehouse-out: $+1.25$\,pp [$N{=}80$] excl.\ F1, $+6.00$\,pp norm.\ / $+5.00$\,pp raw [$N{=}100$] excl.\ Olist).

\begin{table*}[t]
\centering
\caption{Controlled and archived evaluation of Per-Source (\texttt{M}) vs.\ Frozen Base (\texttt{F}), Blanket CTE (\texttt{B}), Coarse Taint (\texttt{Coarse}), and Projected-Key-Only (\texttt{K}) across Matrix-72, pre-frozen held-out \textsc{blind\_clinic} ($15$ in-scope $+ 1$ \texttt{OUT}), \textsc{ContractSemantics-112} ($23$ in $\mathcal{L}_{\text{src}}$), $1{,}113$ archived candidates, and reconstructed Cohort~V \texttt{c5\_f1\_pts\_14}. \texttt{Add.\,Rej.}: extra combined-gate rejections vs.\ \texttt{F}.}
\label{tab:persource_eval}
\footnotesize
\resizebox{\textwidth}{!}{%
\begin{tabular}{@{}lrrrrrrrrrl@{}}
\toprule
& \multicolumn{3}{c}{\textbf{Matrix-72 ($24$S / $48$U)}} & \multicolumn{3}{c}{\textbf{Held-Out-16 ($7$S / $8$U)}} & \textbf{CS-112} & \multicolumn{2}{c}{\textbf{Archived Replay ($1{,}113$)$^*$}} & \textbf{\texttt{c5\_f1\_pts\_14}$^\dagger$} \\
\cmidrule(lr){2-4} \cmidrule(lr){5-7} \cmidrule(lr){9-10}
\textbf{Variant} & \textbf{FA} & \textbf{Rej} & \textbf{\texttt{first\_loss}} & \textbf{FA} & \textbf{Rej} & \textbf{\texttt{first\_loss}} & \textbf{Combined} & \textbf{In-Scope P/U} & \textbf{Gate Add.\,Rej.\ (Arch.\,Ex.)} & \textbf{Verdict} \\
\midrule
\texttt{F} (Frozen Base) & 4/48 & 0/24 & --- & 6/8 & 0/7 & --- & 104/104 & --- & 0 (ref) & Admitted (miss) \\
\texttt{B} (Blanket CTE) & 0/48 & 24/24 & 48/48 & 0/8 & 7/7 & 8/8 & 104/104 & 464 / 21 & 1 (1/1 ex.) & Blocked \\
\texttt{Coarse} (Node Taint) & 0/48 & 24/24 & 36/48 & 0/8 & 7/7 & 2/8 & 104/104 & 163 / 322 & 190 (190/190 ex.) & Blocked (wrong site) \\
\texttt{K} (Proj.\ Key Only) & 0/48 & 12/24 & 24/48 & 0/8 & 6/7 & 0/8 & 104/104 & 470 / 15 & 0 & Blocked \\
\textbf{\texttt{M} (Per-Source)} & \textbf{0/48} & \textbf{0/24} & \textbf{48/48} & \textbf{0/8} & \textbf{0/7} & \textbf{8/8} & \textbf{104/104} & \textbf{478 / 7} & \textbf{0} & \textbf{Blocked (exact site)} \\
\bottomrule
\end{tabular}}
\parbox{\textwidth}{\scriptsize $^*$Cohorts~IV ($694$), VI ($148$), VII ($271$); $485/1{,}113$ ($43.6\%$) candidates ($96/218 = 44.0\%$ Call-2 tasks) lie in $\mathcal{L}_{\text{src}}$ (\texttt{In-Scope P/U}: standalone \texttt{PROVED}/\texttt{UNPROVEN}, $0$ \texttt{UNKNOWN}); remaining $628$ fall back to \texttt{F}. Cohort~V ($60$ tasks, $102$ SQLs) lacked persisted Call-1 contracts and is excluded. $^\dagger$Evaluated separately with archived \texttt{M4} SQL, original \texttt{bird\_formula1} DDL, and a manually reconstructed task contract.}
\end{table*}

\paragraph{Controlled Feedback Factorials (\texttt{B0}/\texttt{E}/\texttt{A}/\texttt{B}/\texttt{C}/\texttt{D}/\texttt{H\_last}, Table~\ref{tab:p0b_ablation}).}
To isolate whether repair gains came from the general deduplication directive, the AST join/key inventory, or \texttt{first\_loss} position marking, we ran two pre-registered $3$-batch conditional Call-3 factorials ($396 + 264 = 660$ trials) locking all $22$ multi-join \texttt{Qwen3-80B} fanouts ($9$ internal-join \texttt{first\_loss}, $13$ last-join; $5$ templates), identical contract, and identical \texttt{F}+\texttt{M} verifier: \texttt{B0} (source only), \texttt{E} (source $+$\,generic existence-deduplication directive naming no alias/keys), \texttt{A} (join/key inventory only), \texttt{B} (inventory $+$\,\texttt{first\_loss}), \texttt{C} (inventory $+$\,directive), \texttt{D} (inventory $+$\,\texttt{first\_loss} $+$\,directive), and \texttt{H\_last} (last-join heuristic $+$\,directive). Every admitted repair was \texttt{M}-certified ($0$ \texttt{OUT} fallbacks, $0$ SW, \texttt{raw=norm}).
Table~\ref{tab:p0b_ablation} delivers a clean negative result on feedback complexity: (1)~once the general deduplication directive is present, \textbf{\texttt{E}, \texttt{C}, and \texttt{D} all reach $66/66$ (\texttt{C}$-$\texttt{E}$=0.0$\,pp across all $5$ leave-one-template-out drops; \texttt{D}$-$\texttt{C}$=0.0$\,pp; \texttt{E}$-$\texttt{B0}$=+81.8$\,pp)}, showing the actionable directive itself drives repair on these templates rather than the join/key inventory or position marking; (2)~without the directive, \texttt{first\_loss} aids repair (\texttt{B}$-$\texttt{A}$=+18.2$\,pp); and (3)~mislocating the join (\texttt{H\_last}) severely degrades internal-join recovery ($5/27=18.5\%$ vs.\ $27/27$ for \texttt{D}, $+81.5$\,pp). Consequently, we adopt \texttt{E} as a cheap default repair directive, while \texttt{M}'s primary verified contribution lies in \emph{sound per-source certification, safe key-dropping admission (\texttt{M} vs.\ \texttt{K}), and auditable join-level diagnostics}.

\begin{table}[t]
\centering
\caption{Conditional $3$-batch Call-3 feedback factorials ($22$ locked \texttt{Qwen3-80B} fanouts $\times 3$ batches $= 66$ trials/arm; $0$ SW, $0$ \texttt{OUT} fallbacks, \texttt{raw=norm}). Fresh \texttt{B0}/\texttt{E}/\texttt{A}/\texttt{C} batch isolates \texttt{C}$-$\texttt{E}; \texttt{A}/\texttt{B}/\texttt{C}/\texttt{D}/\texttt{H\_last} batch isolates \texttt{D}$-$\texttt{C} and \texttt{D}$-$\texttt{H\_last}.}
\label{tab:p0b_ablation}
\footnotesize
\resizebox{\columnwidth}{!}{%
\begin{tabular}{@{}lcccrrr@{}}
\toprule
\textbf{Arm} & \textbf{Inv.} & \textbf{Loc.} & \textbf{Dir.} & \textbf{All ($/66$)} & \textbf{Internal ($/27$)} & \textbf{Tok.} \\
\midrule
\texttt{B0} (Source only) & No & No & No & 12 (18.2\%) & 0 (0.0\%) & 447 \\
\texttt{A} (Inv.\ only) & Yes & No & No & 0--2 ($\le 3.0\%$) & 0 (0.0\%) & 538 \\
\texttt{B} (Inv.\,$+$\,\texttt{first\_loss}) & Yes & Exact & No & 14 (21.2\%) & 3 (11.1\%) & 550 \\
\textbf{\texttt{E} (Source\,$+$\,Directive)} & No & No & Yes & \textbf{66 (100\%)} & \textbf{27 (100\%)} & \textbf{497} \\
\texttt{C} (Inv.\,$+$\,Directive) & Yes & No & Yes & \textbf{66 (100\%)} & \textbf{27 (100\%)} & 588 \\
\texttt{D} (Inv.\,$+$\,\texttt{first\_loss}\,$+$\,Dir.) & Yes & Exact & Yes & \textbf{66 (100\%)} & \textbf{27 (100\%)} & 600 \\
\texttt{H\_last} (Last-join\,$+$\,Dir.) & Yes & Last & Yes & 44 (66.7\%) & 5 (18.5\%) & 600 \\
\bottomrule
\end{tabular}}
\parbox{\columnwidth}{\scriptsize Clustered raw CIs: \texttt{E}$-$\texttt{B0} $+81.8$\,pp $[+63.6,+95.5]$; \texttt{C}$-$\texttt{E} $0.0$\,pp (all $5$ leave-one-template drops $0.0$); \texttt{D}$-$\texttt{C} $0.0$\,pp; \texttt{B}$-$\texttt{A} $+18.2$\,pp $[+4.5,+33.3]$; \texttt{D}$-$\texttt{H\_last} $+81.5$\,pp $[+55.6,+100]$ on internal joins.}
\end{table}

\paragraph{Controlled Suites \& Historical Archived Replay (Table~\ref{tab:persource_eval}).}
Across Matrix-72 ($24$S/$48$U) and pre-frozen held-out \textsc{blind\_clinic} ($7$S/$8$U), \texttt{M} and \texttt{K} blocked all unsafe cases, while \texttt{K} rejected $12/24$ and $6/7$ safe cases vs.\ $0$ for \texttt{M} (also passing Edge-20 and $19/19$ regressions). On the $1{,}113$-candidate archived pool ($485$ in $\mathcal{L}_{\text{src}}$; $628$ fallback to \texttt{F}), neither \texttt{K} nor \texttt{M} changed \texttt{F}'s verdicts (all $7$ standalone \texttt{UNPROVEN} span $2$ tasks already blocked by \texttt{F}), whereas \texttt{Coarse} added $190$ rejections ($112$ SQLs, $40$ task IDs; $190/190$ archived exact, $58/58$ \textsc{Olist} $D_0$-executable). Reconstructed \texttt{c5\_f1\_pts\_14} (manual contract) demonstrates \texttt{M}'s site (\texttt{cte\_qualified\_results/join\_2}); single-parse AST reuse across $5{\times}1{,}113$ runs adds \textbf{$+4.32\%$ P50 ($8.90{\to}9.28$\,ms), $-0.28\%$ P99 ($17.47{\to}17.42$\,ms)}, $1.22$\,ms pure \texttt{M}, $2.75$\,MiB peak.

\begin{table}[t]
\centering
\caption{Separation of evaluation units, primary results, and scope boundaries.}
\label{tab:evidence_scope}
\footnotesize
\resizebox{\columnwidth}{!}{%
\begin{tabular}{@{}ll@{}}
\toprule
\textbf{Evaluation Unit} & \textbf{Primary Result \& Explicit Boundary} \\
\midrule
Frozen C7 ($48{\times}2$) & $71{\to}86$ (SW $17{\to}1$); all $15$ exact gains in \texttt{G1} (vs.\ \texttt{PO}) \\
Contemp.\ C7 ($48{\times}3$) & \texttt{Hybrid-IG} $102/144$ ($89/96$ OAI); \texttt{Qwen3} $34/48$ C1 abst. \\
Targeted C8 ($118$ TO / $120$) & \texttt{F}+\texttt{M(L)} $118/118$ raw vs.\ \texttt{F} $112$, \texttt{K} $51$; not prevalence \\
Factorials \texttt{B0}--\texttt{H} ($660$) & \texttt{E}$=$\texttt{C}$=$\texttt{D} $66/66$ (\texttt{C}$-$\texttt{E}$=0$); \texttt{H\_last} $5/27$ internal \\
Archived ($1{,}113$) & \texttt{M} $0$ add.\ rej.\ vs.\ \texttt{Coarse} $190$; no new catches over \texttt{F} \\
Offline ($98$ blocked) & $16$ edits ($13$/$12$ improved; \texttt{T}-only OK); not online $15$\,s \\
\bottomrule
\end{tabular}}
\end{table}

\subsection{Dual-Fault Counterexample and Offline Bounded Repair}
\label{sec:eval_repair}
On a controlled PG16 January order-sum query (Order~1 Jan~10 $\$100$, two \texttt{'A'} items; Order~2 Jan~31 afternoon $\$130$, one \texttt{'A'} item; ref $\$230.00$), a candidate with both \texttt{<= '2024-01-31'} and a $1{:}N$ join returns $\$200.00$ (abs.\ error $\$30.00$, per-order $\kappa=(2,0)$, $2$ structural faults). Fixing either fault alone strictly worsens snapshot error: temporal-only (\texttt{T}) returns $\$330.00$ (err $\$100.00$, $\kappa=(2,1)$) and multiplicity-only (\texttt{E}/\texttt{D}) returns $\$100.00$ (err $\$130.00$, $\kappa=(1,0)$), while joint repair (\texttt{T}+\texttt{E}/\texttt{D}) reaches $\$230.00$ (err $\$0.00$, $\kappa=(1,1)$); when Order~2 $=\$100$, opposite-signed errors cancel completely ($200=\text{ref}$). Full search-strategy comparisons (fixed-order structural greedy $5/5$ vs.\ scalar greedy $3/5$, tying exhaustive search at $6/7$ with no search-sophistication claim) are archived in our public artifact.

\paragraph{Offline Replay of $98$ Archived Blocked Call-2 Drafts.}
Bounded offline editing ($0$ LLM calls, original contracts) produced $16/98$ verified candidates ($82$ exited: $40$ no site, $39$ re-verify fail, $2$ fanouts lacking contract evidence, $1$ \texttt{SUM(DISTINCT)}). On re-mounted \textsc{WWE} ($585\text{k}$) and \textsc{Olist} ($415\text{k}$) $D_0$--$D_3$ (exact \texttt{Decimal}, $64$ tuples), \textbf{$13$ changed nonmatching$\to$matching and $3$ retained ($16/16$)} under the original protocol ($12\to$matching, $3$ retained, $1$ empty-slice \texttt{NULL}/\texttt{0} strict raw); \texttt{T}-only sufficed on all $8/8$ \texttt{T}+\texttt{E} outputs ($0/8$ \texttt{E}-only), and separate $D_0$ $T_{\text{srv}}$ runs finished in $119.9$\,ms P50 ($374.5$\,ms max)---an offline feasibility replay, not online $15$\,s savings (Table~\ref{tab:evidence_scope}).

\section{Limitations and Conclusion}
\label{sec:limitations}

\paragraph{Limitations and Contribution Semantics Boundary.}
Beyond Remark~\ref{prop:boundary} (C6 operator swaps $7/8$, unmultiplied column swaps $18/72$, Call-1 errors, multi-table CTE fanout), $\mathcal{L}_{\text{src}}$ covers $96/218$ ($44.0\%$) archived Call-2 tasks and $485/1{,}113$ ($43.6\%$) candidates, leaving outer joins, grouped measures, and non-\texttt{SUM} aggregates out of scope. At-most-once uniqueness ($U$) does not prove eligibility containment ($S$/$L$): an inner join on nullable \texttt{nullable\_pid = pid} satisfies $U$ yet drops qualifying \texttt{NULL}-FK rows. Under extended contracts, $U{+}S{+}L$ passed $4/4$ safe and caught $7/7$ unsafe cases, whereas \textbf{$0/218$} original archived contracts carry right-side existence groups (measuring field absence, not unverifiability). On scan-bound Cohort~V ($350$\,ms), \textsc{IntentGuard} ties prompting ($32/60$); on valid $N{:}1$ joins (Cohort~I, VI~\texttt{F5}), plan-only avoids the $1.79$--$2.35$\,s Call-1 cost. Future work targets decoupled Call-1 compilers, live micro-repair, and data-dependent certificates without \texttt{UNIQUE} keys.

\paragraph{Conclusion.}
\textsc{IntentGuard} shifts SQL timeout recovery from preserving an untrusted draft to certifying structural contracts before execution. On frozen Cohort~VII ($71{\to}86/96$, clustered $+15.6$\,pp; SW $17{\to}1/96$) and budget-matched \textsc{Al\-rashed-RT}/\textsc{SE} trials, gating led for all $X \ge 0$ under $\text{Utility}@X$. \texttt{Hybrid-IG} reached $102/144$ ($89/96$ OpenAI) vs.\ $101/144$ for \texttt{T-DET}, saving one call and $2.02$--$5.99$\,s on $6$ temporal repairs while exposing $34/48$ Call-1 abstentions on \texttt{Qwen3-80B}. On targeted Cohort~VIII ($118$ confirmed-timeout runs; $120$ stress runs), \texttt{F} already detected all $22$ fanouts, \texttt{M} avoided all $60$ Call-2 safe rejections of projected-key checking \texttt{K} ($118/118$ vs.\ $51/118$ strict raw), and controlled Call-3 factorials ($660$ trials) showed that a general deduplication directive alone drives the observed repair lift (\texttt{E}$=$\texttt{C}$=$\texttt{D}$=66/66$), while accurate \texttt{first\_loss} avoids the $-81.5$\,pp internal-join penalty of a last-join heuristic.

\FloatBarrier
\bibliographystyle{ACM-Reference-Format}
\bibliography{references}
\end{document}